%% file: LIGO.tex
\documentclass[12pt,english]{article}
\usepackage{lmodern}
\usepackage[T1]{fontenc}
\usepackage[latin9]{inputenc}
\usepackage{amsmath}
\usepackage{amssymb}
\usepackage{esint}

\usepackage{geometry}
\makeatletter
\usepackage{float} % allows forcing plot and table locations with [H]
\usepackage[colorlinks=true, linkcolor=ForestGreen, citecolor=blue]{hyperref}
\usepackage{cite}
\usepackage{babel}
\usepackage{mathdots}
\usepackage{amsfonts}
\usepackage{mathrsfs}
\usepackage{amsmath}
\usepackage{esint}
\usepackage{graphicx}
\usepackage{youngtab}
\usepackage{multicol}
\usepackage{multirow}
\usepackage{slashed}
\usepackage{simplewick}
\usepackage{braket}
\usepackage{bm}
\usepackage{relsize}
\usepackage[dvipsnames,table,xcdraw]{xcolor}
\usepackage{subfigure}
\usepackage{feynmp}
\usepackage{pifont}
\usepackage{cancel}
\numberwithin{equation}{section}
\input{macros.txt}

\allowdisplaybreaks

\makeatother

\usepackage[dvipsnames]{xcolor}

\begin{document}

\author{Wan-Zhe Feng$^a$\footnote{Email: vicf@tju.edu.cn},~~~Huai-Ke Guo$^{b,c}$\footnote{Email: guohuaike@ucas.ac.cn},~~~Sheng-Jie Liu$^a$\footnote{Email: lsjm\_1206@tju.edu.cn},~~~Ru-Han Rao$^{a}$\footnote{Email: raoruhan922\_@tju.edu.cn}\\~\\
$^{a}$ \textit{\small{Center for Joint Quantum Studies and Department of Physics,}}\\
\textit{\small{School of Science, Tianjin University, Tianjin 300350, PR. China}}\\
$^{b}$ \textit{\small{International Centre for Theoretical Physics Asia-Pacific (ICTP-AP),}}\\
\textit{\small{University of Chinese Academy of Sciences (UCAS), Beijing, PR.  China.}}\\
$^{c}$ \textit{\small{Taiji Laboratory for Gravitational Wave Universe (Beijing/Hangzhou),}}\\
\textit{\small{University of Chinese Academy of Sciences (UCAS), Beijing, PR.  China.}}}

\date{}

\title{Constraining High-Scale $U(1)$ Phase Transitions with LIGO--Virgo--KAGRA O1--O4a data}

\maketitle

\begin{abstract}

We investigate the stochastic gravitational wave background from supercooled
first-order phase transitions in $U(1)$ gauge extensions of the Standard Model,
focusing on the $U(1)_x$ and $U(1)_{B-L}$ models with symmetry breaking scales of $10^6$--$10^9~{\rm GeV}$.
Using a gauge-independent formulation of low-temperature phase transitions,
we obtain model-intrinsic predictions for the tunneling action and the resulting gravitational wave spectra.
We identify characteristic trends in high-scale phase transitions and their gravitational wave signals,
and explain their physical origins through the underlying phase transition and percolation dynamics.
LIGO--Virgo--KAGRA (LVK) data provide an important probe of high-scale new physics
by constraining the gravitational wave signals produced by strong first-order phase transitions.
We confront the predicted sound wave spectra with LVK O1--O4a data
through a Bayesian analysis that jointly models the phase transition signal
and a background from unresolved compact binary coalescences.
Comparing the predicted peak amplitudes and frequencies with the
resulting $95\%$ credible region yields constraints on the macroscopic
transition parameters and microscopic model parameters, excluding a
subset of strong supercooled transitions within the explored ranges.
For representative benchmarks, conventional gauge-dependent calculations,
including those in Landau gauge, can lead to different conclusions regarding
exclusion by the LVK data, underscoring the importance of the gauge-independent formulation.
Our results demonstrate the reach of current gravitational wave
observations into high-scale gauge sectors and provide benchmarks
with weaker signals for future tests by the Einstein Telescope and Cosmic Explorer.
\end{abstract}

\newpage{}

%\tableofcontents{}
{\hrule height 0.4mm \hypersetup{colorlinks=black,linktocpage=true}
\tableofcontents
\vspace{0.5cm}
\hrule height 0.4mm}
\newpage{}

\section{Introduction}\label{Sec:intro}

Gravitational wave observations provide a new opportunity to investigate
new physics through the cosmological evolution of the early Universe~\cite{Caldwell:2022qsj,Caprini:2018mtu}.
Among the possible primordial sources, first-order phase transitions are
particularly compelling: the nucleation and expansion of bubbles lead to
bubble collisions and bulk plasma motion, which can generate a
stochastic gravitational wave background (GWB) that carries information about
the underlying symmetry breaking dynamics~\cite{Kamionkowski:1993fg,Hindmarsh:2013xza,Mazumdar:2018dfl,Athron:2023xlk}.
Such signals offer a direct probe of new gauge and scalar sectors beyond the Standard Model (SM),
including hidden sectors whose interactions with SM
particles may be too weak for conventional experimental searches.
With the microscopic origin of dark matter still unidentified, developing
observational access to these sectors remains a central task in particle physics and cosmology.
Gravitational waves are especially valuable in this context because
their production does not require sizable portal interactions with
the SM, and they can preserve information about hidden sector
dynamics from epochs well before the big bang nucleosynthesis (BBN).

The connection between cosmological phase transitions and gravitational
wave observations has motivated extensive studies of dark sector symmetry
breaking~\cite{Schwaller:2015tja,Jaeckel:2016jlh,Jinno:2016knw,Addazi:2016fbj,Chao:2017vrq,Addazi:2017gpt,Marzola:2017jzl,Baldes:2018emh,Marzo:2018nov,Breitbach:2018ddu,Fairbairn:2019xog,Nakai:2020oit,Addazi:2020zcj,Kierkla:2022odc,Fujikura:2023lkn,Ertas:2021xeh,Wang:2022akn,Chen:2023rrl,Bringmann:2023opz,Li:2023bxy,Kanemura:2023jiw,Bringmann:2023iuz,Banik:2024zwj,Feng:2024pab,Balan:2025uke,Baules:2025pww,Goncalves:2024lrk,Costa:2025csj,Li:2025nja,Wang:2026wwp,Feng:2025wvc,Feng:2026iqo,Houtz:2025ogg,Mahapatra:2026fyv,Feng:2026pso,Baruch:2026iwn,Biondini:2026uds,Sahoo:2026dnw},
and gauged extensions of the SM~\cite{Anderson:1991zb,Carrington:1991hz,Arnold:1992rz,Kajantie:1996mn,Grojean:2004xa,Morrissey:2012db}.
$U(1)$ is the simplest gauge extension of the SM.
In a hidden $U(1)_x$ model, the new gauge boson mediates interactions among dark sector particles,
which provides a well-motivated framework for dark matter physics.
The $U(1)_{B-L}$ extension offers a framework for exploring the connection
between $B-L$ symmetry and the cosmic matter--antimatter asymmetry.
In the minimal model, anomaly cancellation requires three right-handed
neutrinos, which can acquire large Majorana masses through $B-L$ breaking
and fit naturally into grand unified theories.
In either model, symmetry breaking in the early Universe can proceed through
a first-order phase transition and generate a stochastic gravitational wave background.

The resulting spectrum probes the transition dynamics through a small set of macroscopic quantities,
including the phase transition strength $\alpha$, the effective inverse duration $\beta/H_\ast$ inferred from the
characteristic bubble separation, the bubble wall velocity $v_w$,
and the reheating temperature $T_{\rm reh}$ governing the subsequent cosmological redshift.
These quantities are, more fundamentally, determined by the
microscopic couplings, particle content, and symmetry breaking scale.
Since new symmetries can break over a wide range of scales, their
gravitational wave signatures can span the frequency bands accessible
to pulsar timing arrays, space-based interferometers, and ground-based observatories.
This complementarity makes gravitational wave searches
a means of exploring particle physics far beyond the energies directly accessible at colliders.

Ground-based gravitational wave detectors provide a direct probe of
symmetry breaking far above the electroweak scale.
The LVK frequency band, extending from tens to thousands of hertz,
is particularly relevant to the strong signals generated by
high-scale supercooled phase transitions~\cite{Romero:2021kby,Jiang:2022mzt,Badger:2022nwo,KAGRA:2025swt}.
Searches for a stochastic background using LVK O1--O4a data
have found no statistically significant signal~\cite{Virgo:2025aai,LIGOScientific:2026mjf}, placing upper limits
that constrain benchmark models whose predicted spectra exceed
the observational bounds~\cite{KAGRA:2025swt}.
These results already test regions of microscopic parameter space
that support sufficiently strong first-order phase transitions.
Benchmarks producing weaker signals remain promising targets for
the Einstein Telescope (ET)~\cite{Punturo:2010zza,Hild:2010id}
and Cosmic Explorer (CE)~\cite{LIGOScientific:2016wof,Evans:2021gyd}, whose improved
sensitivity will enable their detection or further exclusion.
Current limits and future searches thus offer complementary means
of investigating high-scale symmetry breaking.
Realizing this potential requires reliable predictions connecting
the microscopic model parameters to the phase transition dynamics
and the resulting gravitational wave spectra.

%Supercooled first-order phase transitions are especially promising
%sources of large gravitational wave signals
%\cite{Jinno:2016BL,Ellis:2019oqb,Feng:2026iqo}.
%When the Universe remains in the metastable phase well below the
%critical temperature, the vacuum energy can become substantial relative
%to the radiation energy density. Its release during the transition can
%then drive strong bubble and plasma dynamics. The resulting signal
%depends on how this energy is partitioned and on whether the transition
%successfully completes, making a consistent treatment of nucleation,
%percolation, and reheating essential. In the Abelian models considered
%here, the low-temperature formulation provides an appropriate framework
%for studying such transitions. Its defining condition, that the
%percolation temperature is well below the relevant gauge boson mass,
%is distinct from the supercooling condition $T_p\ll T_c$.
%Keeping this distinction explicit is important when identifying the
%parameter regions that support large and physically consistent signals.

A central theoretical issue in making these predictions is the gauge
dependence of the finite-temperature effective potential~\cite{Patel:2011th,Garny:2012cg}.
Evaluated at an arbitrary scalar background, the potential is an
off-shell quantity, and an inconsistent truncation of the effective
action can introduce dependence on the gauge fixing parameter into
the tunneling action and the predicted gravitational wave spectrum.
A gauge-independent framework was developed for a zero-temperature
toy model in~\cite{Metaxas:1995ab} and subsequently extended to high-temperature
phase transitions~\cite{Patel:2011th,Garny:2012cg,Andreassen:2014eha,Andreassen:2014gha,Arunasalam:2021zrs,Lofgren:2021ogg,Hirvonen:2021zej,Zhu:2025pht,Liu:2025ipj,Liu:2026ask,Ou:2026yos}, using the Nielsen identities, consistent coupling
power counting, and a derivative expansion of the effective action.
The gauge-independent low-temperature formulation developed
in~\cite{Feng:2025wvc,Feng:2026iqo} is particularly well suited to describing
supercooled phase transitions~\cite{Leitao:2015fmj,Megevand:2016lpr,Kobakhidze:2017mru,Iso:2017uuu,Ellis:2019oqb,Wang:2020jrd,Ellis:2020nnr,Nakai:2020oit,Addazi:2020zcj,Kawana:2022fum,Freese:2022qrl,Lewicki:2022pdb,Kierkla:2022odc,Sagunski:2023ynd,Madge:2023dxc,Fujikura:2023lkn,Athron:2023mer,Ghosh:2023aum,Athron:2023rfq,Goncalves:2024lrk,Athron:2025pog,Costa:2025csj,Li:2025nja,Feng:2025wvc,Feng:2026iqo,Feng:2026pso,Wang:2026wwp,Pascoli:2026tuu,Huang:2026qdc,Musumeci:2026jum,Li:2026uhm,Cho:2026bah,Das:2026rwf},
which are promising sources of strong gravitational wave signals that can be tested against
current LVK data and future observations by ET and CE.
This formulation incorporates the thermal contributions relevant
to barrier formation and provides an approximately gauge-independent tunneling action,
with residual gauge variation demonstrated numerically to remain small for the benchmarks and gauge ranges tested.
It therefore offers a theoretically consistent framework for
connecting supercooled phase transitions to gravitational wave observations.

%In this work, we apply the low-temperature formulation to study high-scale
%symmetry breaking and the resulting gravitational wave signals in the minimal
%$U(1)_x$ and $U(1)_{B-L}$ extensions of the SM.
%We consider scalar vacuum expectation values in the range $10^6$--$10^9\,\mathrm{GeV}$.
In this work, we apply this low-temperature formulation to high-scale
$U(1)_x$ and $U(1)_{B-L}$ symmetry breaking, focusing on scalar vacuum
expectation values of order $10^6$--$10^9~{\rm GeV}$.
In the $U(1)_x$ model, the hidden sector may be in thermal equilibrium with the SM
plasma or follow an independent thermal history. We introduce no new
fermions charged under $U(1)_x$. In the $U(1)_{B-L}$ model, the only new
fermions are the three right-handed neutrinos required for anomaly cancellation.
Their Majorana masses arise from spontaneous $B-L$ breaking.
Since the two models share an Abelian Higgs sector, we describe their
phase transition dynamics in a common framework while retaining the thermal
and radiative contributions specific to each model.
For each successful transition, we calculate the
nucleation history, characteristic bubble separation, reheating
temperature, and gravitational wave spectrum, thereby relating the
microscopic gauge coupling, scalar quartic coupling, and symmetry
breaking scale to observable signal properties.

Our scans show that phase transitions associated with higher symmetry breaking scales favor lower percolation temperatures relative to the gauge boson mass and smaller quartic couplings. The maximal gravitational wave amplitude remains approximately independent of the symmetry breaking scale as it varies from low to high values, provided that the number of relativistic degrees of freedom changes only mildly. We provide detailed physical interpretations of these two trends based on the underlying phase transition and percolation dynamics.
For representative benchmarks, we further show that conventional
gauge-dependent calculations, including those in the commonly used Landau gauge,
lead to exclusion conclusions opposite to those obtained with the gauge-independent formulation,
underscoring the importance of using the gauge-independent formulation to interpret gravitational wave
constraints on supercooled phase transitions.

Using the gauge-independent formulation of supercooled phase transitions
in high-scale $U(1)$ gauge sectors, we confront the predicted sound wave
spectra with LVK O1--O4a data through a Bayesian analysis
that includes a background from unresolved compact binary coalescences.
We compare the resulting posterior constraints on the peak amplitude
and frequency with the model predictions and translate them into
constraints on the microscopic parameters.
This analysis identifies which strong supercooled transitions within
the explored parameter ranges are already constrained by current
observations and provides concrete targets for future searches.
Our aim is to establish a quantitative connection between high-scale
Abelian symmetry breaking, approximately gauge-independent
low-temperature tunneling dynamics, and the observational reach
of ground-based gravitational wave detectors.

The remainder of this paper is organized as follows.
In Section~\ref{Sec:HighScaleU1PT}, we present the low-temperature
effective action formulation and its application to the $U(1)_x$ and $U(1)_{B-L}$ models.
In Section~\ref{Sec:HighScaleU1GW}, we describe the
phase transition and gravitational wave calculations,
present the parameter scans, and explain the scaling properties of the results.
Section~\ref{Sec:U1LIGO} introduces the O1--O4a data analysis and
discusses its implications for the two models.
We conclude and present an outlook in Section~\ref{Sec:con}.

\section{Gauge-independent formulation of low-temperature phase transitions at high scales}
\label{Sec:HighScaleU1PT}

Gauged $U(1)$ sectors provide simple and well-motivated extensions of the SM in which a new symmetry breaking phase transition can occur far above the electroweak scale. If the transition is first order, the associated stochastic GWB provides a direct probe of the symmetry breaking dynamics. In this work we consider high-scale Abelian sectors with symmetry breaking scales
\begin{equation}
v_A\sim 10^6-10^9~{\rm GeV}\,,
\end{equation}
for which the resulting gravitational wave signal can lie in the frequency range probed by ground-based interferometers such as LIGO--Virgo--KAGRA.

The characteristic peak frequency scales approximately as
\begin{equation}
f_{\rm peak}
\sim
10~{\rm Hz}
\left(\frac{T_\ast}{10^6~{\rm GeV}}\right)
\left(\frac{\beta/H_\ast}{100}\right)
\times \mathcal{O}(1)\,,
\label{eq:U1_frequency_scaling}
\end{equation}
where $T_\ast$ denotes the temperature at gravitational wave production, which we take to be the reheating temperature after the phase transition, and $\beta/H_\ast$ characterizes the inverse duration of the transition. Therefore, a high-scale phase transition with $T_\ast\sim 10^4-10^7~{\rm GeV}$ can naturally generate gravitational waves in the Hz--kHz range, depending on the duration of the transition and the amount of supercooling.

In this work we study two representative realizations,
\begin{equation}
U(1)_A=U(1)_x
\qquad {\rm and}\qquad
U(1)_A=U(1)_{B-L}\,.
\end{equation}
The first is a general dark $U(1)_x$ sector, under which the SM particles are neutral. This case is a minimal Abelian Higgs model with a dark gauge boson and a dark Higgs field, possibly supplemented by additional $U(1)_x$-charged dark sector matter. The second is the gauged $U(1)_{B-L}$ model, in which all SM fermions carry $B-L$ charge and anomaly cancellation requires three right-handed neutrinos. The breaking of $U(1)_{B-L}$ generates their Majorana masses and naturally realizes the Type-I seesaw mechanism.

Although the two models have different particle content and different thermal histories, their phase transition dynamics share the same Abelian Higgs structure. We therefore first present the common finite-temperature potential and the gauge-independent low-temperature formulation for a generic $U(1)_A$ sector. We then discuss the model-dependent ingredients for $U(1)_x$ and $U(1)_{B-L}$ separately, emphasizing in particular the thermal masses and the calculation of the transition strength $\alpha_{\rm tot}$.

In this paper, we focus on low-temperature phase transitions, for which the transition temperature is parametrically smaller than the characteristic mass scale of the broken phase. In the $U(1)$ sector, the low-temperature regime corresponds to $T_p\ll M_X$, where $M_X$ denotes the dark photon mass. Such transitions are especially important for gravitational wave searches.
First, the transition strength can be enhanced since the low transition temperature suppresses the radiation energy density at the time of the transition. Second, delayed nucleation can lead to a larger characteristic bubble size, corresponding to a smaller $\beta/H_\ast$. Third, for sufficiently strong transitions, the bubble walls may become highly relativistic or enter the runaway regime, increasing the fraction of released energy stored in scalar-field gradients and thereby enhancing the bubble collision contribution to the gravitational wave spectrum.

The null result of current LVK searches for a stochastic GWB can be used to constrain the parameter space of high-scale $U(1)$ sectors through the chain
\begin{equation}
{\rm LVK~data}
\quad \Longrightarrow \quad
\Omega_{\rm GW}(f)
\quad \Longrightarrow \quad
\left(
\alpha,\frac{\beta}{H_\ast},T_\ast,v_w
\right)
\quad \Longrightarrow \quad
\left(
g_A,v_A,\lambda_A,\cdots
\right).
\end{equation}
Thus, observational limits in the Hz--kHz frequency range are translated first into constraints on the macroscopic phase transition parameters and subsequently into constraints on the underlying microscopic model parameters.

\subsection{A generic high-scale Abelian Higgs sector}
\label{Sec:GenericU1A}

We first consider a generic Abelian Higgs sector based on a general gauged $U(1)_A$ symmetry. The symmetry breaking scalar is denoted by $\Phi_A$, with $U(1)_A$ charge $q_A$, and the corresponding gauge boson is denoted by $X_\mu$. The relevant Lagrangian is
\begin{equation}
\mathcal{L}_A
=
-\frac{1}{4}X_{\mu\nu}X^{\mu\nu}
+
\left|D_\mu \Phi_A\right|^2
+
\mu_A^2\Phi_A^\dagger\Phi_A
-
\lambda_A(\Phi_A^\dagger\Phi_A)^2
+
\mathcal{L}_{\rm matter}
+
\mathcal{L}_{\rm portal}\,,
\label{eq:GenericU1L}
\end{equation}
where
\begin{equation}
D_\mu\Phi_A
=
\left(\partial_\mu-iq_Ag_AX_\mu\right)\Phi_A\,.
\end{equation}
The terms $\mathcal{L}_{\rm matter}$ and $\mathcal{L}_{\rm portal}$ are model dependent.
In a secluded $U(1)_x$ sector, they may describe dark sector matter and portal interactions with the SM, respectively.
In the $U(1)_{B-L}$ model, $\mathcal{L}_{\rm matter}$ includes the gauge
interactions of the SM fermions and the three right-handed neutrinos.
In this work, we focus on the \emph{minimal realization} of each extension and
introduce no new fermions beyond those required for anomaly cancellation.

Expanding the scalar around a classical background,
\begin{equation}
\Phi_A
=
\frac{1}{\sqrt{2}}
\left(
\phi_c+h+iG
\right)\,,
\end{equation}
the tree-level potential is
\begin{equation}
V_{\rm tree}(\phi_c)
=
-\frac{\mu_A^2}{2}\phi_c^2
+
\frac{\lambda_A}{4}\phi_c^4\,.
\label{eq:GenericTree}
\end{equation}
At zero temperature, the gauge boson mass is $M_X=q_Ag_Av_A$,
where the vacuum expectation value $v_A$ is determined by minimizing the full effective potential.

The finite-temperature effective potential can be written as
\begin{equation}
V_{\rm eff}(\phi_c,T_A,\xi)
=
V_{\rm tree}
+
V_{\rm CW}(\phi_c,\xi)
+
V_T(\phi_c,T_A,\xi)
+
V_{\rm daisy}(\phi_c,T_A,\xi)\,,
\label{eq:GenericVeff}
\end{equation}
where $T_A$, henceforth denoted by $T$, is the temperature of the $U(1)_A$ thermal bath.
For the $U(1)_x$ sector, we will discuss two thermal configurations:
thermal equilibrium with the SM and thermal decoupling from the SM.
In both cases, we assume equal background temperatures at percolation, $T=T_v=T_p$,
where $T_v$ denotes the SM bath temperature.

In a general $R_\xi$ gauge, the gauge-field determinant contains not only the three massive vector polarizations, but also one unphysical scalar gauge mode. It is therefore useful to write the one-loop potential before the cancellation with the ghost contribution is made explicit. The field-dependent masses are
\begin{align}
M_X^2(\phi)
&=
q_A^2g_A^2\phi^2\,,\qquad
m_{X_0}^2(\phi) = m_c^2(\phi)
= \xi M_X^2(\phi)\,,
\\
m_h^2(\phi)
&= -\mu_A^2 + 3\lambda_A\phi^2\,,\qquad
m_G^2(\phi) = -\mu_A^2 + \lambda_A\phi^2+\xi M_X^2(\phi)\,,
\end{align}
%\begin{align}
%M_X^2(\phi)
%&=
%q_A^2g_A^2\phi^2\,,\qquad
%m_{X_0}^2(\phi) = m_c^2(\phi)
%= \xi M_X^2(\phi)\,,
%\\
%m_h^2(\phi)
%&= -\mu_A^2 + 3\lambda_A\phi^2\,,\\
%m_G^2(\phi)
%&= -\mu_A^2 + \lambda_A\phi^2+\xi m_X^2(\phi)\,,
%\end{align}
where $m_{X_0}^2$ denotes the unphysical scalar mode from the gauge-field determinant, while $m_c^2$ is the ghost mass.

The one-loop Coleman--Weinberg potential in the $\overline{\rm MS}$ scheme can then be written as
\begin{align}
V_{\rm CW}^{(1)}(\phi)
&=
\frac{3M_X^4}{64\pi^2}
\left(
\ln\frac{M_X^2}{\Lambda^2}
-\frac56
\right)
+\frac{m_{X_0}^4}{64\pi^2}
\left(
\ln\frac{m_{X_0}^2}{\Lambda^2}
-\frac32
\right)
-\frac{2m_c^4}{64\pi^2}
\left(
\ln\frac{m_c^2}{\Lambda^2}
-\frac32
\right)
\nonumber\\
&+
\frac{m_h^4}{64\pi^2}
\left(
\ln\frac{m_h^2}{\Lambda^2}
-\frac32
\right)
+
\frac{m_G^4}{64\pi^2}
\left(
\ln\frac{m_G^2}{\Lambda^2}
-\frac32
\right)
+
\Delta V_{\rm CW}^{\rm matter}(\phi)\,.
\label{eq:GenericCWFullRxi}
\end{align}
The second term is the contribution of the unphysical scalar component of the gauge field, while the third term is the ghost contribution. Since $m_{X_0}^2=m_c^2=\xi M_X^2$, these two terms partially cancel, leaving the net unphysical gauge sector contribution in the $R_\xi$ gauge
\begin{equation}
V_{\xi,{\rm net}}^{(1)}(\phi)
=
-\frac{m_c^4}{64\pi^2}
\left(
\ln\frac{m_c^2}{\Lambda^2}
-\frac32
\right)\,.
\label{eq:NetUnphysicalGaugeContribution}
\end{equation}
In Landau gauge, $\xi=0$, the unphysical gauge-mode and ghost contributions vanish as $m_c^4\ln m_c^2\to0$.
In our analysis of supercooled phase transitions, we set the renormalization scale $\Lambda$ equal to the $U(1)_A$ gauge boson mass.

The common bosonic thermal contribution is
\begin{equation}
V_T^{\rm bos}
=
\frac{T^4}{2\pi^2}
\left[
J_B\left(\frac{m_h^2}{T^2}\right)
+
3J_B\left(\frac{M_X^2}{T^2}\right)
+
J_B\left(\frac{m_G^2}{T^2}\right)
-
J_B\left(\frac{m_c^2}{T^2}\right)
\right]\,,
\label{eq:GenericVT}
\end{equation}
where the last term sums over the unphysical scalar gauge mode and the ghost contributions.
Additional field-dependent matter contributions are model dependent and will be specified in
Sections~\ref{sec:U1x} and~\ref{sec:U1BL}.

Daisy resummation accounts for the thermal screening of bosonic Matsubara zero modes.
The gauge boson daisy contribution is
\begin{equation}
V_{\rm daisy}^{X}
=
-\frac{T}{12\pi}
\left[
\left(M_X^2+\Pi_{X_L}(T)\right)^{3/2}
-M_X^3
\right]\,,
\label{eq:GenericDaisyGauge}
\end{equation}
where only the longitudinal gauge mode receives the Debye correction $\Pi_{X_L}$ at leading order.
For the radial $U(1)_A$ Higgs scalar and the Goldstone boson,
conventional daisy resummation makes the replacements
\begin{equation}
m_h^2\rightarrow m_h^2+\Pi_h(T)\,,
\qquad
m_G^2\rightarrow m_G^2+\Pi_G(T)
\end{equation}
in the one-loop zero-mode cubic terms. The thermal masses
$\Pi_{X_L}$, $\Pi_h$, and $\Pi_G$ depend on the couplings and
particle content of the plasma.
In the low-temperature formulation introduced below,
the Goldstone contribution is evaluated using a dressed mass that
already incorporates the corresponding thermal self-energy correction,
and thus we omit a separate Goldstone daisy term to avoid double counting.

\subsection{Gauge-independent low-temperature formulation}
\label{Sec:GenericGaugeIndependentLT}

The effective potential evaluated at a fixed background field value is an off-shell quantity and generally depends on the gauge-fixing parameter $\xi$. Therefore, a phase transition calculation based directly on a fixed gauge potential may lead to gauge-dependent tunneling actions and gauge-dependent gravitational wave predictions. To avoid this issue, we organize the calculation using the gauge-independent low-temperature formulation.

The gauge dependence of the effective action is controlled by the Nielsen identity,
\begin{equation}
\xi\frac{\partial S_{\rm eff}}{\partial\xi}
=
-\int {\rm d}^4x\,
\frac{\delta S_{\rm eff}}{\delta\phi_c(x)}
C(x)\,,
\label{eq:GenericNielsen}
\end{equation}
where $C(x)$ is the Nielsen function. This identity implies that the gauge variation of the effective action vanishes on configurations satisfying the equations of motion, provided the loop and derivative expansions are organized consistently.

We use the derivative expansion
\begin{equation}
S_{\rm eff}
=
\int {\rm d}^4x
\left[
\overline{V}_{\rm eff}(\phi_c)
+
\frac{1}{2}Z(\phi_c)(\partial_\mu\phi_c)^2
+\mathcal{O}(\partial^{4})\right]\,,
\end{equation}
where $Z(\phi_c)$ is the field strength renormalization factor.
Throughout this paper, $\overline{V}_{\rm eff}(\phi,T)
\equiv V_{\rm eff}(\phi,T)-V_{\rm eff}(\phi_{\rm FV},T)$
denotes the effective potential with its false vacuum value subtracted.
The Nielsen function is also expanded as $C(x) = C_0(x) + \mathcal{O}(\partial^2)$ where $C_0(x)$ is the Nielsen coefficient.

The low-temperature regime is defined by
\begin{equation}
T_p\ll M_X=q_Ag_Av_A\,,
\label{eq:GenericLTCondition}
\end{equation}
where $T_p$ is the percolation temperature. This condition should be distinguished from supercooling. The low-temperature criterion compares the transition temperature with the heavy mass scale in the broken phase, whereas supercooling characterizes the delay of the transition relative to the critical temperature.
However, as explored in~\cite{Feng:2026iqo}, benchmark points satisfying the low-temperature validity condition $T_p/M_X \lesssim 0.2$ can be regarded as undergoing at least moderately supercooled phase transitions. Therefore, the study of supercooled phase transitions is naturally suited to the low-temperature formulation.

In the broken phase region, where $\phi_c\sim v_A$ and $M_X(\phi_c)/T\gg1$, thermal corrections from heavy particles are Boltzmann suppressed. Near the origin, however, the gauge boson becomes light and its thermal contribution is important. Expanding the gauge boson contribution for $M_X(\phi_c)\ll T$, one obtains
\begin{equation}
V_T^{X}(\phi_c,T)
=
\frac{3T^4}{2\pi^2}
J_B\!\left(
\frac{q_A^2g_A^2\phi_c^2}{T^2}
\right) \simeq
-\frac{\pi^2T^4}{30}
+
\frac{q_A^2g_A^2T^2}{8}\phi_c^2
-
\frac{q_A^3g_A^3T}{4\pi}\phi_c^3
+\cdots\,.
\label{eq:GenericSmallField}
\end{equation}
The positive thermal mass term can stabilize the origin, while the cubic term and the daisy-resummed gauge contribution generate a barrier. A successful low-temperature first-order phase transition therefore requires the tree-level tachyonic mass and quartic coupling to be sufficiently small that the loop-induced thermal barrier can compete with the tree-level scalar potential,
which motivates the low-temperature power counting
\begin{equation}
\lambda_A\sim g_A^4\,,
\qquad
\mu_A^2\sim g_A^4\phi_c^2\,.
\label{eq:GenericLTCounting}
\end{equation}
With this counting, the leading low-temperature potential is chosen to be explicitly gauge independent:
\begin{align}
V_{\rm LO}^{\rm LT}
&=
-\frac{\mu_A^2}{2}\phi_c^2
+
\frac{\lambda_A}{4}\phi_c^4
+
\frac{3M_X^4}{64\pi^2}
\left(
\log\frac{M_X^2}{\Lambda^2}
-\frac{5}{6}
\right)
\nonumber\\
&+
V_{\rm daisy}^{X}(\phi_c,T)
+
\frac{T^4}{2\pi^2}
\left[
J_B\left(\frac{m_h^2}{T^2}\right)
+
3J_B\left(\frac{M_X^2}{T^2}\right)
\right]
+
\Delta V_{\rm LO}^{\rm matter}\,.
\label{eq:GenericVLO}
\end{align}
Here $\Delta V_{\rm LO}^{\rm matter}$ denotes possible model-dependent field-dependent matter contributions, such as the right-handed neutrino contribution in the $U(1)_{B-L}$ model. The explicitly gauge-dependent Goldstone and ghost contributions are assigned to the subleading action,
\begin{equation}
V_{\rm NLO}^{\rm LT}
=
\frac{\widetilde m_G^4}{64\pi^2}
\left(
\log\frac{\widetilde m_G^2}{\Lambda^2}
-\frac{3}{2}
\right)
-
\frac{m_c^4}{64\pi^2}
\left(
\log\frac{m_c^2}{\Lambda^2}
-\frac{3}{2}
\right)
+\frac{T^4}{2\pi^2}
\left[
J_B\left(\frac{\widetilde m_G^2}{T^2}\right)
-
J_B\left(\frac{m_c^2}{T^2}\right)
\right]\,,
\label{eq:GenericVNLO}
\end{equation}
where we evaluate the Goldstone contribution using the dressed mass
\begin{equation}
\widetilde m_G^2(\phi_c,T)
=
\frac{1}{\phi_c}
\frac{\partial V_{\rm LO}^{\rm LT}(\phi_c,T)}{\partial\phi_c}
+m_c^2\,.
\end{equation}
The derivative acts at fixed $T$ on the full leading-order potential.
Using this mass in both the Coleman--Weinberg
term and $J_B$ incorporates the Goldstone self-energy correction.
We therefore omit a separate Goldstone daisy term to avoid double counting.
The dark Higgs daisy term is also neglected since it is
numerically subdominant over the field range examined.

The field strength renormalization and the leading Nielsen coefficient are
\begin{equation}
Z(\phi_c)
=
1+Z_{q_A^2g_A^2}+\mathcal{O}(g_A^4)\,,
\end{equation}
with
\begin{equation}
Z_{q_A^2g_A^2}
\simeq
\frac{q_A^2g_A^2}{16\pi^2}
\left(
\xi\log\frac{m_c^2}{\Lambda^2}
+
3\log\frac{M_X^2}{\Lambda^2}
+\xi
\right)\,,
\label{eq:GenericZ}
\end{equation}
and
\begin{equation}
C_0(\phi_c)
=
-\frac{\xi q_A^2g_A^2\phi_c}{32\pi^2}
\log\frac{m_c^2}{\Lambda^2}
+\mathcal{O}(g_A^4)\,.
\label{eq:GenericC}
\end{equation}

The bounce profile is determined from the gauge-independent leading-order potential,
\begin{equation}
\nabla^2\phi_b
=
\left.
\frac{\partial V_{\rm LO}^{\rm LT}}{\partial\phi_c}
\right|_{\phi_c=\phi_b}\,,
\qquad
\phi_b(r\to\infty)=0\,,
\qquad
\phi_b'(0)=0\,.
\label{eq:GenericBounce}
\end{equation}
The tunneling action is organized into leading and subleading
contributions, both evaluated on the leading-order bounce $\phi_b$:
\begin{align}
S_0^{\rm LT}
&=
\int {\rm d}^3x
\left[
\overline{V}_{\rm LO}^{\rm LT}(\phi_b)
+
\frac{1}{2}(\partial_i\phi_b)^2
\right]\,,\label{eq:GenericS0}
\\
S_1^{\rm LT}
&=
\int {\rm d}^3x
\left[
\overline{V}_{\rm NLO}^{\rm LT}(\phi_b)
+
\frac{1}{2}Z_{q_A^2g_A^2}(\phi_b)(\partial_i\phi_b)^2
\right]\,.
\label{eq:GenericS1}
\end{align}
%where the leading and subleading effective potential are given by
%Eqs.~\eqref{eq:GenericVLO} and~\eqref{eq:GenericVNLO}, respectively, and
%the field-strength renormalization at this order is given by Eq.~\eqref{eq:GenericZ}.
Since the leading-order potential and the associated bounce are
independent of $\xi$, $S_0^{\rm LT}$ is manifestly gauge independent.
The gauge dependence of the subleading contribution is governed
by the Nielsen relations at the retained order,
\begin{equation}
\xi\frac{\partial V_{\rm LO}^{\rm LT}}{\partial\xi}=0\,,
\qquad
\xi\frac{\partial Z_{q_A^2g_A^2}}{\partial\xi}
=
-2\frac{\partial C_0}{\partial\phi_c}\,,
\qquad
\xi\frac{\partial V_{\rm NLO}^{\rm LT}}{\partial\xi}
+C_0
\frac{\partial V_{\rm LO}^{\rm LT}}{\partial\phi_c}
=\Delta_{\rm NI}(\phi_c, T, \xi)\,,
\label{eq:GenericNielsenRelations}
\end{equation}
where $\Delta_{\rm NI}$ is the thermal Nielsen residual associated
with the thermal terms retained in Eqs.~\eqref{eq:GenericVLO} and~\eqref{eq:GenericVNLO}.
It quantifies the departure from exact cancellation in the Nielsen identity for the effective potential
within the approximate low-temperature formulation.

The gauge variation of $S_1^{\rm LT}$ reduces to an integral of this residual.
Integration over the gauge fixing parameter at fixed temperature gives~\cite{Feng:2026iqo}
\begin{equation}
S_1^{\rm LT}(T,\xi_2)-S_1^{\rm LT}(T,\xi_1)
=
\int_{\xi_1}^{\xi_2}
\frac{{\rm d}\xi}{\xi}
\int_0^\infty {\rm d}r\,4\pi r^2\,
\overline{\Delta}_{\rm NI}
[\phi_b(r);T,\xi]\,,
\label{eq:gaugevariation}
\end{equation}
where $\overline{\Delta}_{\rm NI}$ denotes the Nielsen residual with its false vacuum value subtracted.
For the representative benchmarks and gauge interval examined in~\cite{Feng:2026iqo},
this variation is numerically small compared with both $S_1^{\rm LT}$ and the total action
$S_0^{\rm LT}+S_1^{\rm LT}$.
These calculations establish the approximate gauge independence
of the low-temperature tunneling action within the tested domain,
with the remaining gauge dependence controlled by the integrated thermal Nielsen residual.
\emph{We have also verified that the residual gauge dependence remains well controlled
for the high-scale supercooled benchmarks explored here.}

\subsection{The high-scale $U(1)_x$ sector}\label{sec:U1x}
\label{Sec:U1xCase}

We first consider a general high-scale dark $U(1)_x$ sector. The minimal field content consists of a dark Higgs field $\Phi_x$ with charge $q_x=1$ and a dark gauge boson $A'_\mu$. The relevant identifications are
\begin{equation}
g_A=g_x\,,
\qquad
v_A=v_x\,,
\qquad
\lambda_A=\lambda_x\,,
\qquad
q_A=1\,,
\qquad
M_X=M_{A'}=g_xv_x\,.
\end{equation}
The tree-level potential is
\begin{equation}
V_x(\phi_c)
=
-\frac{\mu_x^2}{2}\phi_c^2
+
\frac{\lambda_x}{4}\phi_c^4\,.
\end{equation}
In the minimal case, no SM particle is charged under $U(1)_x$. The SM therefore does not contribute to the $U(1)_x$ gauge boson Debye mass, nor does it acquire a field-dependent mass from the dark Higgs background.

The scalar thermal masses are
\begin{equation}
\Pi_{h_x}(T)
=
\Pi_G(T)
=
T^2
\left(
\frac{\lambda_x}{3}
+
\frac{g_x^2}{4}
\right).
\label{eq:U1xScalarThermalMass}
\end{equation}
The longitudinal dark gauge boson Debye mass is
\begin{equation}
\Pi_{A'_L}(T)
=
g_x^2T^2
\left(
\frac{1}{3}
+
\frac{1}{6}
\sum_{\rm Weyl} q_f^2
\right)\,,
\label{eq:U1xGaugeThermalMassGeneral}
\end{equation}
where the sum includes the contributions from all Weyl fermions, including both left- and right-handed chiral components.
For the minimal dark Higgs sector without additional light charged fermions in the dark plasma, this reduces to
\begin{equation}
\Pi_{A'_L}(T)
=
\frac{1}{3}g_x^2T^2\,.
\label{eq:U1xGaugeThermalMass}
\end{equation}
If additional light $U(1)_x$-charged fermions are present and thermalized, their contributions should be added according to Eq.~\eqref{eq:U1xGaugeThermalMassGeneral}. Only the longitudinal gauge mode receives this Debye mass at leading order.

The pressure relevant for the $U(1)_x$ phase transition is the pressure of the plasma participating in the transition, given by
\begin{equation}
p_x(\phi_c,T)
=
-
V_{\rm eff}^{x}(\phi_c,T)
+
\frac{\pi^2}{90}g_{{\rm rad},x}T^4\,.
\label{eq:U1xPressure}
\end{equation}
Here, $V_{\rm eff}^{x}$ contains the field-dependent contributions from the dark Higgs, Goldstone boson, ghost, and dark gauge boson,
%while $g_{{\rm rad},x}$ accounts for additional relativistic dark sector degrees of freedom not already included through field-dependent thermal functions.
while $g_{{\rm rad},x}$ accounts for relativistic degrees of freedom whose masses are independent of the dark Higgs background and which are therefore not included in $V_{\rm eff}^{x}$.
SM particles are neutral under $U(1)_x$ and thus they do not contribute to $V_{\rm eff}^{x}$.

\emph{In this work, we consider two thermal configurations of the $U(1)_x$
sector: thermal equilibrium with the SM and thermal decoupling from the SM.}
In both cases, we assume equal background temperatures at percolation, $T=T_v=T_p$.
%For the decoupled case, this equality is an
%assumption about the background thermal state and does not imply
%thermal contact between the sectors.
When the two sectors are in thermal equilibrium, all relativistic
SM degrees of freedom whose thermal contributions are not already
included in the effective potential enter the field-independent
radiation contribution $g_{{\rm rad},x}$.
When the sectors are thermally decoupled, $g_{{\rm rad},x}$ includes
only additional relativistic dark degrees of freedom that are in
equilibrium with the dark plasma, have masses independent of the
dark Higgs background, and are not already included in the effective
potential. The SM radiation is then accounted for separately in
the total cosmological energy density and Hubble rate.

When the $U(1)_x$ sector is in thermal equilibrium with the SM plasma,
the transition strength is defined as
\begin{equation}
\alpha_{\rm tot}^{x}
=\frac{\Delta\bar{\theta}_x(T_p)}
{3w_f^{\rm tot}(T_p)}\,,
\label{eq:U1xTotal}
\end{equation}
where $w_f^{\rm tot}=w_f^x+w_{\rm SM}$ is the total enthalpy density
of the common plasma in the symmetric phase.
The numerator denotes the pseudotrace difference between the false and true phases,
\begin{equation}
\Delta\bar{\theta}_x(T)
\equiv \bar{\theta}_f(T)-\bar{\theta}_t(T)\,,
\qquad
\bar{\theta}_i(T)
\equiv \rho_i(T)-\frac{p_i(T)}{c_{s,t}^2(T)}\,,
\quad i=f,t\,,
\end{equation}
where $\rho_i$ and $p_i$ are the energy density and pressure of
the common plasma in phase $i$, respectively, and $c_{s,t}^2$
is its sound speed squared in the true phase. The same $c_{s,t}^2$ is used in both pseudotraces.

When the two sectors are thermally decoupled, only the dark plasma
participates in the fluid motion generated by the transition.
The strength parameter governing its hydrodynamic evolution is therefore
\begin{equation}
\alpha_x
=
\frac{\Delta\bar{\theta}_x(T_p)}
{3w_f^x(T_p)}\,,
\end{equation}
where $w_f^x$ is the dark sector enthalpy density in the symmetric phase.
In the decoupled case, the pseudotrace is evaluated using the dark sector energy density, pressure, and true-phase sound speed.
The corresponding strength normalized to the total
cosmological enthalpy is
\begin{equation}
\alpha_{\rm tot}^{x}
=\alpha_x\,
\frac{w_f^x(T_p)}
{w_f^x(T_p)+w_{\rm SM}(T_p)}\,.
\end{equation}
Thus, in the decoupled case, the efficiency factors are evaluated
using $\alpha_x$, while the gravitational wave energy density is
normalized to the total cosmological energy density.

The computational map for the $U(1)_x$ sector is therefore
\begin{equation}
F_x
\left(
v_x\,,\,g_x\,,\,\lambda_x
\right)\equiv
\left(
T_p\,,\,
\alpha_{\rm tot}^{x}\,,\,
\frac{\beta}{H_\ast}\,,\,
v_w\,,\,
T_{\rm reh}\,,\,
f_{\rm GW}\,,\,
\Omega_{\rm GW}h^2
\right)\,.
\label{eq:U1xMap}
\end{equation}

\subsection{The high-scale $U(1)_{B-L}$ sector}\label{sec:U1BL}
\label{Sec:BLCase}

We next consider the gauged $U(1)_{B-L}$ model. The symmetry breaking scalar $\Phi$ carries charge $q_{B-L}=2$, and the corresponding gauge boson is denoted by $Z_{B-L}$. The relevant identifications are
\begin{equation}
g_A=g_{B-L}\,,
\qquad
v_A=v_{B-L}\,,
\qquad
\lambda_A=\lambda_\Phi\,,
\qquad
q_A=2\,,
\qquad
M_{Z_{B-L}}=2g_{B-L}v_{B-L}\,.
\end{equation}
The scalar potential is
\begin{equation}
V_{B-L}(\phi_c)
=
-\frac{\mu_\Phi^2}{2}\phi_c^2
+
\frac{\lambda_\Phi}{4}\phi_c^4\,.
\end{equation}
The right-handed neutrinos couple to the $B-L$ Higgs through
\begin{equation}
\mathcal{L}\supset
-\frac{1}{2}
\sum_i
\left(
y_{N_i}\Phi\,\overline{N_i^c}N_i
+
{\rm h.c.}
\right),
\end{equation}
which gives
\begin{equation}
m_{N_i}^2(\phi_c)
=
\frac{y_{N_i}^2}{2}\phi_c^2\,,
\qquad
M_{N_i}
=
\frac{y_{N_i}}{\sqrt{2}}v_{B-L}\,.
\label{eq:BLNeutrinoMass}
\end{equation}
Dynamics involving right-handed neutrinos, including a detailed seesaw analysis,
are presented in a recent study~\cite{Feng:2025cmi}.

The right-handed neutrinos contribute to the field-dependent effective potential,
\begin{align}
\Delta V_{\rm CW}^{N}
&=
-
\sum_i
\frac{2m_{N_i}^4}{64\pi^2}
\left(
\log\frac{m_{N_i}^2}{\Lambda^2}
-\frac{3}{2}
\right),
\\
\Delta V_T^{N}
&=
-
\frac{T^4}{2\pi^2}
\left[
2\sum_i
J_F\left(\frac{m_{N_i}^2}{T^2}\right)
\right].
\label{eq:BLNeutrinoPotential}
\end{align}
If $y_{N_i}\sim g_{B-L}$, these fermionic Coleman-Weinberg terms enter at the same parametric order
as the gauge contribution in the low-temperature expansion.
For sufficiently small $y_{N_i}$, the right-handed neutrino contributions
can be retained numerically but remain subdominant in the phase transition dynamics.
\emph{In this work, we focus on this regime, in which right-handed
neutrinos have only a minor impact on the phase transition and the resulting gravitational wave predictions.}

The scalar and Goldstone thermal masses are
\begin{equation}
\Pi_h(T)
=
\Pi_G(T)
=
T^2
\left(
\frac{\lambda_\Phi}{3}
+
g_{B-L}^2
+
\frac{1}{24}\sum_i y_{N_i}^2
\right).
\label{eq:BLScalarThermalMass}
\end{equation}
Compared with the $U(1)_x$ case, the gauge contribution is different since the $B-L$ Higgs has charge $q_{B-L}=2$, and there is an additional contribution from the Majorana Yukawa couplings.

The longitudinal $B-L$ gauge boson receives a Debye mass from all relativistic particles carrying $B-L$ charge. For an Abelian gauge boson,
\begin{equation}
\Pi_{Z_{B-L},L}(T)
=
g_{B-L}^2T^2
\left(
\frac{1}{3}\sum_{\substack{\rm complex\\{\rm scalars}}} Q_s^2
+
\frac{1}{6}\sum_{\substack{\rm Weyl\\L,R}} Q_f^2 \right)\,,
\label{eq:AbelianDebyeGeneral}
\end{equation}
where in the minimal $U(1)_{B-L}$ model, the complex scalar has $Q_\Phi=2$.
For one generation of SM fermions plus one right-handed neutrino,
\begin{equation}
\sum_{\rm Weyl}Q_{B-L}^2 =
6\left(\frac{1}{3}\right)^2
+
3\left(\frac{1}{3}\right)^2
+
3\left(\frac{1}{3}\right)^2
+
2(1)^2
+
1(1)^2
+
1(1)^2 = \frac{16}{3}\,,
\end{equation}
where the six terms correspond to $Q_L$, $u_R$, $d_R$, $L_L$, $e_R$, and $N_R$, respectively. For three generations,
the sum is thus
\begin{equation}
\sum_{\rm Weyl}Q_{B-L}^2=16\,.
\end{equation}
Therefore,
\begin{equation}
\Pi_{Z_{B-L},L}(T)
=
g_{B-L}^2T^2
\left(
\frac{4}{3}
+
\frac{16}{6}
\right)
=
4g_{B-L}^2T^2\,.
\label{eq:BLGaugeThermalMass}
\end{equation}
This result assumes that the SM fermions, the three right-handed neutrinos, and the $B-L$ Higgs are relativistic and thermalized near the symmetric phase. Although the right-handed neutrinos acquire Majorana masses after $U(1)_{B-L}$ breaking, they are light near $\phi_c\simeq0$ and therefore contribute to the Debye mass in the small-field region relevant for the daisy-resummed potential. Their contributions are Boltzmann suppressed only in the broken phase region where $m_{N_i}(\phi_c)\gg T$.

The calculation of the transition strength is analogous to that for the $U(1)_x$ sector in thermal equilibrium with the SM. Since SM fermions carry $B-L$ charge and the two sectors share a common thermal bath, the radiation background associated with the $B-L$ transition includes the relativistic SM degrees of freedom. The pressure can be written as
\begin{equation}
p_{B-L}(\phi_c,T)
=
-
V_{\rm eff}^{B-L}(\phi_c,T)
+
\frac{\pi^2}{90}g_{{\rm rad},B-L}T^4\,,
\label{eq:BLPressure}
\end{equation}
where $V_{\rm eff}^{B-L}$ includes the field-dependent contributions from the $B-L$ Higgs, Goldstone boson, ghost, $Z_{B-L}$ gauge boson, and right-handed neutrinos, whereas the radiation factor $g_{{\rm rad},B-L}$ accounts for relativistic species whose masses are independent of $\phi_c$, including the SM degrees of freedom in the common thermal bath.

The transition strength relevant for the gravitational wave calculation is then
\begin{equation}
\alpha_{\rm tot}^{B-L}
=
\frac{\Delta\bar{\theta}_{B-L}(T_p)}
{3w_f^{B-L}(T_p)}\,,
\label{eq:BLAlpha}
\end{equation}
where $w_f^{B-L}$ denotes the total enthalpy density of the common SM and $U(1)_{B-L}$ thermal bath in the symmetric phase.

The computational map for the $U(1)_{B-L}$ sector is
\begin{equation}
F_{B-L}
\big(
v_{B-L}\,,\,g_{B-L}\,,\,\lambda_\Phi\,,\,\{y_{N_i}\}
\big)\equiv
\left(
T_p\,,\,
\alpha_{\rm tot}^{B-L}\,,\,
\frac{\beta}{H_\ast}\,,\,
v_w\,,\,
T_{\rm reh}\,,\,
f_{\rm GW}\,,\,
\Omega_{\rm GW}h^2
\right)\,.
\label{eq:BLMap}
\end{equation}

\section{Gravitational waves from high-scale gauged $U(1)$ phase transitions}\label{Sec:HighScaleU1GW}

\subsection{Phase transition quantities and gravitational wave spectra}
\label{Sec:U1GWCalc}

For both the $U(1)_x$ and $U(1)_{B-L}$ models, the thermal tunneling rate per unit volume is given by~\cite{Linde:1981zj}
\begin{equation}
\Gamma(T)
=
T^4
\left[
\frac{S_3(T)}{2\pi T}
\right]^{3/2}
{\rm e}^{-S_3(T)/T}\,.
\label{eq:ThermalTR}
\end{equation}
In the gauge-independent low-temperature formulation,
the three-dimensional bounce action through subleading order is
\begin{equation}
S_3(T)
=
S_0^{\rm LT}(T)
+
S_1^{\rm LT}(T)\,,
\label{eq:GIfullAction}
\end{equation}
where $S_0^{\rm LT}$ and $S_1^{\rm LT}$ are the leading and subleading contributions to the thermal tunneling action,
as given in Eqs.~\eqref{eq:GenericS0} and~\eqref{eq:GenericS1}, respectively.
In this work, we obtain the bounce solution using \textbf{CosmoTransitions}~\cite{Wainwright:2011kj}.

Since quantum tunneling can become important at sufficiently low temperatures,
the use of the thermal tunneling exponent in the
supercooled regime requires comparing the thermal and quantum channels.
For the high-scale supercooled phase transitions considered in both the
$U(1)_x$ and $U(1)_{B-L}$ models, we have verified that
$S_3(T)/T \ll S_4(T)$ throughout the temperature range relevant
for percolation, where $S_4(T)$ is the action of the approximately
$O(4)$-symmetric quantum bounce.
This hierarchy establishes the dominance of the thermal $O(3)$ channel over quantum tunneling,
justifying the use of $S_E=S_3(T)/T$ in our nucleation and percolation calculations.

The Hubble rate includes both radiation and vacuum energy contributions,
\begin{equation}
H^2(T)
\simeq
\frac{1}{3M_{\rm Pl}^2}
\left[
\frac{\pi^2}{30}g_\ast(T)T^4
+
\Delta V_{\rm eff}(T)
\right]\,,
\label{eq:U1Hubble}
\end{equation}
where\footnote{
In the supercooled regime relevant for nucleation and percolation,
$\left|T\,{{\rm d}\Delta V_{\rm eff}(T)}/{{\rm d}T} \right| \ll \Delta V_{\rm eff}(T)$,
and thus the energy density difference between the phases satisfies
$\Delta\rho(T)\simeq \Delta V_{\rm eff}(T)$.
We therefore approximate the vacuum contribution in Eq.~\eqref{eq:U1Hubble} by $\Delta V_{\rm eff}(T)$.}
\begin{equation}
\Delta V_{\rm eff}(T)
\equiv
V_{\rm eff} [\phi_{\rm FV}(T),T ]
-
V_{\rm eff} [\phi_{\rm TV}(T),T ]\,.\label{DeltaVeff}
\end{equation}
%where $\Delta V_{\rm eff}(T)=V_{\rm eff}(\phi_{\rm FV},T)-V_{\rm eff}(\phi_{\rm TV},T)$.

The critical temperature $T_c$ is defined by the degeneracy of the false and true vacua.
The nucleation temperature $T_n$ is estimated by
\begin{equation}
\int_{T_n}^{T_c}
\frac{{\rm d}T}{T}
\frac{\Gamma(T)}{H^4(T)}
\simeq1\,.
\label{eq:U1Tn}
\end{equation}
For supercooled transitions, the nucleation temperature alone is not sufficient to characterize the completion of the transition~\cite{Ellis:2018mja}.
We therefore compute the false vacuum fraction,
\begin{equation}
P_f(T)=\exp[-I(T)]\,,\label{eq:false_vacuum_fraction}
\end{equation}
with
\begin{equation}
I(T)
=
\frac{4\pi}{3}
\int_T^{T_c}{\rm d}T'
\frac{\Gamma(T')}{T'^4H(T')}
\left[
\int_T^{T'}
\frac{v_w {\rm d}T''}{H(T'')}
\right]^3\,. \label{eq:percolation_I}
\end{equation}
The percolation temperature is defined by
\begin{equation}
P_f(T_p)=0.7\,.\label{eq:percolation_condition}
\end{equation}
We also require the transition to complete, which is checked by the existence of an end temperature $T_{\rm end}$ satisfying $P_f(T_{\rm end})\lesssim0.01$, together with
\begin{equation}
\frac{{\rm d}}{{\rm d}t}
\left[
a^3(t)P_f(t)
\right]
\leq0\,.
\label{eq:U1Completion}
\end{equation}

%When the nucleation rate is well approximated by an exponential time dependence, the conventional inverse duration parameter is
%\begin{equation}
%\frac{\beta}{H_\ast}
%=
%T
%\frac{{\rm d}}{{\rm d}T}
%\left(
%\frac{S_3}{T}
%\right)_{T=T_p}\,.
%\label{eq:U1Beta}
%\end{equation}
%For strongly supercooled transitions, however, the nucleation rate may not grow exponentially, and Eq.~\eqref{eq:U1Beta} may not reliably characterize the transition. We thus calculate the mean bubble separation directly from the full nucleation history. The physical bubble number density at the percolation temperature is
For strongly supercooled transitions, the characteristic inverse duration of the transition is determined from the mean bubble separation. The physical bubble number density at the percolation temperature~\cite{Ellis:2018mja} is given by
\begin{equation}
n_b(T_p)
=
T_p^3
\int_{T_p}^{T_c}{\rm d}T'\,
\frac{\Gamma(T')P_f(T')}
{T'^4H(T')}\,,
\label{eq:nb_Tp}
\end{equation}
and hence
\begin{equation}
R_p \equiv
R(T_p)
= n_b(T_p)^{-1/3}
=\left[
T_p^3
\int_{T_p}^{T_c}{\rm d}T'\,
\frac{\Gamma(T')P_f(T')}
{T'^4H(T')}
\right]^{-1/3}\,.
\label{eq:U1Rstar}
\end{equation}
The mean bubble separation in Hubble units at percolation is therefore
\begin{equation}
H_p R_p
=
\left[
\frac{n_b(T_p)}{H_p^3}
\right]^{-1/3},
\qquad
H_p\equiv H(T_p).
\label{eq:HRstar_nb}
\end{equation}
The corresponding effective inverse duration parameter is then defined as
\begin{equation}
\frac{\beta_{\rm eff}}{H_p}
\equiv
(8\pi)^{1/3}
\frac{v_w}{H_p R_p}\,.
\label{eq:beta_eff_Rstar}
\end{equation}
%For an exponentially growing nucleation rate, $\beta_{\rm eff}/H_\ast$ reduces to the conventional result in Eq.~\eqref{eq:U1Beta}. In our numerical analysis, we use the $R_\ast$-based definition in Eq.~\eqref{eq:beta_eff_Rstar}, which remains applicable to strongly supercooled transitions.
For simplicity, this effective quantity is denoted by $\beta/H_p$ in the following discussion.

\paragraph{Efficiency factors and wall acceleration}

We determine the efficiency factors by comparing the driving pressure
on the bubble wall with the leading-order frictional pressure.
The leading-order friction arises from $1\to1$ transmission, in which
a plasma particle crosses the wall without emitting additional particles.
As its mass changes across the wall, the component of its momentum
normal to the wall also changes. The resulting momentum transfer to
the wall gives rise to a frictional pressure, which
%in the ultrarelativistic limit
is approximated by~\cite{Bodeker:2009qy,Espinosa:2010hh}
\begin{equation}
P_{\rm LO}
=
\sum_i \frac{c_i k_i \Delta m_i^2}{24} T_p^2\,,
\label{eq:P_LO}
\end{equation}
where $c_i=1$ for bosons and $c_i=1/2$ for fermions, $k_i$ counts
the degrees of freedom of species $i$, and $\Delta m_i^2$ is the
change in its field-dependent mass squared across the wall.

In the leading-order friction approximation, the threshold strength
for a runaway wall is defined by
\begin{equation}
\alpha_\infty
\equiv
\frac{P_{\rm LO}}{\rho_R}\,,
\label{eq:alpha_infty_eff}
\end{equation}
where $\rho_R$ is the radiation energy density of the plasma
participating in the wall dynamics. We use the same plasma
normalization for the hydrodynamic strength parameter entering
the efficiency factors,
\begin{equation}
\alpha \equiv
\begin{cases}
\alpha_{\rm tot}^{x}\,, & \text{for } U(1)_x \text{ in thermal equilibrium with the SM}\,,\\
\alpha_x\,, & \text{for } U(1)_x \text{ thermally decoupled from the SM}\,,\\
\alpha_{\rm tot}^{B-L}\,, & \text{for } U(1)_{B-L}\,.
\end{cases}
\end{equation}
In the equilibrium cases, $\rho_R$ includes contributions from both the SM and $U(1)$ sectors.
In the decoupled case, only the dark sector contributes to $\rho_R$.
We use the hydrodynamic strength $\alpha$ to evaluate the efficiency factors and retain $\alpha_{\rm tot}$ in
the gravitational wave spectra to normalize the signal to the total cosmological energy density.

In the numerical analysis, we determine the wall regime by comparing the
driving pressure $\Delta V(T_p)=V_f(T_p)-V_t(T_p)$ directly with the
leading-order frictional pressure $P_{\rm LO}$. For the strongly
supercooled transitions considered here, the temperature-derivative term
$(T_p/4)\,\partial_T\Delta V|_{T_p}$ is small in magnitude compared with
$\Delta V(T_p)$, and the squared sound speeds in both phases remain close to $1/3$.
We therefore use $\alpha\simeq\Delta V(T_p)/\rho_R$ to express
the pressure criterion in terms of $\alpha$ and $\alpha_\infty$.

For $\Delta V(T_p)<P_{\rm LO}$, corresponding to $\alpha<\alpha_\infty$
in this approximation, the driving pressure is insufficient to
overcome the leading-order friction, and the wall cannot run away.
In this regime, we estimate the bubble wall velocity $v_w$
using the local thermal equilibrium (LTE) hydrodynamic approach~\cite{Ai:2023see}.
We therefore set $\kappa_{\rm col}=0$ and evaluate the sound wave
efficiency using the hydrodynamic fitting formula~\cite{Giese:2020rtr,Giese:2020znk}
\begin{equation}
\kappa_{\rm sw}
=\kappa\left(\alpha,c_{s,f}^2,c_{s,t}^2,v_w\right)\,.
\end{equation}

For $\Delta V(T_p)>P_{\rm LO}$, corresponding to $\alpha>\alpha_\infty$ in the same approximation,
leading-order friction alone cannot balance the driving pressure.
We therefore include friction from transition radiation.
In a $1\to N$ splitting process,
a particle crossing the wall emits one or more additional particles, such as a gauge boson~\cite{Bodeker:2017cim}.
The difference between the incoming particle's momentum normal to the wall
and the sum of the outgoing particles' momenta in that direction is transferred to the wall.
We approximate the resulting frictional pressure by~\cite{Hoche:2020ysm,Ellis:2020nnr}
\begin{equation}
P_{\rm NLO}
\simeq 0.005 \times 3\,g_A^2 \gamma^2 T_p^4
= 0.015\,g_A^2 \gamma^2 T_p^4\,,
\end{equation}
where the factor of three counts the physical polarizations of the
massive $U(1)$ gauge boson, $g_A$ is the corresponding gauge coupling,
and $\gamma$ is the Lorentz factor of the bubble wall.
Here we adopt the effective gauge-coupling factor $3g_A^2$,
following the prescription used for the $U(1)_{B-L}$ model in~\cite{Ellis:2020nnr}.

For a $U(1)_A$ gauge boson with $m_A(\phi)=q_Ag_A\phi$, one has $g=q_Ag_A$, and hence
\begin{equation}
\sum_a k_a g^2
=
3\,(q_Ag_A)^2\,.
\end{equation}
The equilibrium Lorentz factor is obtained from $\Delta V=P_{\rm LO}+P_{\rm NLO}$,
\begin{equation}
\gamma_{\rm eq}
=
\left(
\frac{\Delta V-P_{\rm LO}}
{{P}_{\rm NLO}/\gamma^2}
\right)^{1/2}\,.
\label{eq:gamma_eq}
\end{equation}
In the absence of transition-radiation friction, the wall Lorentz factor grows approximately as $\widetilde{\gamma}_*=2R_*/(3R_0)$ at collision~\cite{Ellis:2019oqb}, where $R_*$ is the characteristic bubble radius and $R_0$ is the initial bubble radius. We therefore use
\begin{equation}
\gamma_*
=
\min\left[
\widetilde{\gamma}_*,\gamma_{\rm eq}
\right],
\qquad
\widetilde{\gamma}_*
=
\frac{2}{3}\frac{R_*}{R_0}\,.
\label{eq:gamma_star}
\end{equation}
The scalar field collision efficiency is then approximated by~\cite{Ellis:2020nnr}
\begin{equation}
\kappa_{\rm col}
=
\begin{cases}
\left[
1-\dfrac{1}{3}
\left(
\dfrac{\widetilde{\gamma}_*}{\gamma_{\rm eq}}
\right)^2
\right]
\left(
1-\dfrac{\alpha_\infty}{\alpha}
\right)\,,
&
\widetilde{\gamma}_*<\gamma_{\rm eq}\,,
\\[1.2em]
\dfrac{2}{3}
\dfrac{\gamma_{\rm eq}}{\widetilde{\gamma}_*}
\left(
1-\dfrac{\alpha_\infty}{\alpha}
\right)\,,
&
\widetilde{\gamma}_*>\gamma_{\rm eq}\,.
\end{cases}
\label{eq:kappa_col}
\end{equation}
Thus, $\kappa_{\rm col}$ is sizable only when the wall is still accelerating at collision. If the wall reaches $\gamma_{\rm eq}$ before collision, transition radiation suppresses the collision contribution and transfers more energy to the plasma. We assign the remaining released energy to sound waves~\cite{Ellis:2019oqb} by defining
\begin{equation}
\alpha_{\rm eff}
=
\alpha(1-\kappa_{\rm col})\,,
\end{equation}
and use
\begin{equation}
\kappa_{\rm sw}
=
\frac{\alpha_{\rm eff}}{\alpha}
\frac{
\alpha_{\rm eff}
}{
0.73+0.083\sqrt{\alpha_{\rm eff}}+\alpha_{\rm eff}
}\,.
\label{eq:kappa_sw_eff}
\end{equation}
A large $\kappa_{\rm col}$ thus suppresses the sound wave contribution,
whereas a small $\kappa_{\rm col}$ leaves more energy in the plasma and can make the plasma contribution dominant.
%The turbulence efficiency is parametrized as $\kappa_{\rm tb}=\epsilon\kappa_{\rm sw}$,
%with $\epsilon=0.1$ as suggested by numerical simulations~\cite{Hindmarsh:2015qta}.

\paragraph{Reheating temperature}

For low-temperature phase transitions, the percolation temperature $T_p$ can be much lower than the temperature of the radiation bath after the transition. After the phase transition completes at $T_{\rm end}$, assuming rapid reheating and negligible expansion during the reheating stage, energy conservation gives\footnote{
During a cosmological first-order phase transition,
the total energy density and pressure can be decomposed into equilibrium
phase-averaged contributions and an additional nonequilibrium component.
The latter accounts for energy transferred out of the equilibrium phase average,
including energy stored in bubble walls and bulk fluid motion,
and its energy density is denoted by $\rho_X$.
A refined calculation of the reheating temperature incorporating
this component is presented in~\cite{Feng:2027SIGW}.
We find that this refinement does not appreciably affect the results reported here.}
\begin{equation}
\rho_{\rm rad}(T_{\rm reh})
=
\rho_{\rm rad}(T_{\rm end})
+
\Delta\rho(T_{\rm end})\,,
\end{equation}
and thus
\begin{equation}
\frac{\pi^2}{30}g_\ast(T_{\rm reh})T_{\rm reh}^4
=
\frac{\pi^2}{30}g_\ast(T_{\rm end})T_{\rm end}^4
+
\Delta\rho(T_{\rm end})\,.
\end{equation}
Using the free energy density difference defined in Eq.~\eqref{DeltaVeff}, the corresponding energy density difference is
\begin{equation}
\Delta\rho(T)
=
\Delta V_{\rm eff}(T)
-
T\frac{{\rm d}\Delta V_{\rm eff}(T)}{{\rm d}T}\,.
\end{equation}
%The derivative is evaluated along the temperature-dependent false- and true-vacuum branches.
For a strongly supercooled phase transition, %vacuum-dominated transition,
$\Delta V_{\rm eff}(T)$  varies only mildly with temperature near $T_{\rm end}$, and thus
\begin{equation}
\Delta\rho(T_{\rm end})
\simeq
\Delta V_{\rm eff}(T_{\rm end})\,.
\end{equation}

Hence, the reheating temperature is
\begin{equation}
T_{\rm reh}
=
\left\{
\frac{g_\ast(T_{\rm end})}
{g_\ast(T_{\rm reh})}
\left[1+\alpha_\rho(T_{\rm end})\right]
\right\}^{1/4}
T_{\rm end}\,,
\end{equation}
where
\begin{equation}
\alpha_\rho(T_{\rm end})
\equiv
\frac{\Delta\rho(T_{\rm end})}
{\rho_{\rm rad}(T_{\rm end})}\,.
\end{equation}
If the transition completes and reheats rapidly after percolation, one may take $T_{\rm end}\simeq T_p$.

Although the temperature can increase substantially during reheating, the scale factor changes negligibly in the rapid-reheating limit, while the total energy density, and hence the Hubble rate, remains approximately continuous. The mean bubble separation and the effective inverse duration are therefore still determined from the bubble distribution at percolation, whereas $T_{\rm reh}$ is used to evaluate the subsequent cosmological redshift and the relativistic degrees of freedom entering the present-day gravitational wave spectrum.

For the thermally decoupled $U(1)_x$ sector,
$T_{\rm reh}$ denotes the dark sector temperature after reheating,
and the radiation density and degrees of freedom
in the above energy conservation equations refer only to the dark bath.
The SM bath remains unheated,
with $T_{v,\rm reh}\simeq T_{v,\rm end}\simeq T_p$ for rapid completion and reheating.
Assuming no subsequent entropy transfer between the sectors,
cosmological redshifting follows from the SM temperature and conservation of its comoving entropy,
while the Hubble rate includes both sectors.

\paragraph{Gravitational wave spectrum}

%The gravitational wave spectrum is computed as the sum of bubble collisions, sound waves, and magnetohydrodynamic turbulence,
%\begin{equation}
%h^2\Omega_{\rm GW}(f)
%=
%h^2\Omega_{\phi}(f)
%+
%h^2\Omega_{\rm sw}(f)
%+
%h^2\Omega_{\rm tb}(f)\,.
%\label{eq:U1GWsum}
%\end{equation}
%The relative importance of these contributions depends on the transition strength, bubble wall velocity, sound speeds in the two phases, and the runaway condition. The runaway threshold is estimated as
%\begin{equation}
%\alpha_\infty
%=
%\frac{1}{18}
%\frac{
%\sum_i g_i c_i \Delta m_i^2 T_p^2
%}
%{w_f(T_p)}\,,
%\label{eq:U1AlphaInfinity}
%\end{equation}
%where the sum runs over all species that acquire a mass during the transition. In the $U(1)_x$ case this includes the dark gauge boson and scalar modes, together with any additional dark-sector particles whose masses depend on $\phi_c$. In the $U(1)_{B-L}$ case it also includes the right-handed neutrinos when they are thermally populated and gain mass during the transition.

The present-day gravitational wave spectrum receives contributions from sound waves~\cite{Hindmarsh:2015qta,Hindmarsh:2017gnf,Cai:2023guc,Caprini:2024gyk,Zou:2026hnb}, which are typically dominant, and bubble collisions~\cite{Kosowsky:1992vn,Huber:2008hg,Cutting:2018tjt}, while the contribution from turbulence~\cite{Caprini:2009yp} remains subdominant throughout the parameter range considered and is therefore neglected in the numerical calculations.
The gravitational wave spectrum is thus computed as the sum of sound waves and bubble collisions
with each component parametrized as~\cite{Caprini:2015zlo}
\begin{equation}
	h^{2}\Omega(f)=h^{2}\Omega^{{\rm peak}}\mathcal{S}(f)\,,
\end{equation}
where $\Omega^{{\rm peak}}$ is the peak amplitude and $\mathcal{S}$ the spectral shape function.
The two contributions are:
\begin{enumerate}
	\item bubble collision
	\begin{align}
		h^{2}\Omega_{\phi}(f) & =1.67\times10^{-5}\frac{0.11v_{w}^{3}}{0.42+v_{w}^{2}}\Bigl(\frac{100}{g_{\ast}(T_{{\rm reh}})}\Bigr)^{1/3}\Bigl(\frac{\kappa_{{\rm col}}\alpha_{{\rm tot}}}{1+\alpha_{{\rm tot}}}\Bigr)^{2}\Bigl(\frac{\beta}{H_{p}}\Bigr)^{-2}\mathcal{S}_{\phi}(f)\,,\\
		\mathcal{S}_{\phi}(f) & =\frac{3.8(f/f_{\phi})^{2.8}}{1+2.8(f/f_{\phi})^{3.8}}\,,\\
		f_{\phi} & =1.6\times10^{-7}\,\Bigl(\frac{g_{\ast}(T_{{\rm reh}})}{100}\Bigr)^{1/6}\Bigl(\frac{T_{{\rm reh}}}{1\,{\rm GeV}}\Bigr)\Bigl(\frac{\beta}{H_{p}}\Bigr)\Bigl(\frac{0.62}{1.8-0.1v_{w}+v_{w}^{2}}\Bigr)\,{\rm Hz}\,.
	\end{align}
	\item sound wave
	\begin{align}
		h^{2}\Omega_{{\rm sw}}(f) & =2.65\times10^{-6}v_{w}\Bigl(\frac{100}{g_{\ast}(T_{{\rm reh}})}\Bigr)^{1/3}\Bigl(\frac{\kappa_{{\rm sw}}\alpha_{{\rm tot}}}{1+\alpha_{{\rm tot}}}\Bigr)^{2}\Bigl(\frac{\beta}{H_{p}}\Bigr)^{-1}\mathcal{S}_{{\rm sw}}(f)\,,\\
		\mathcal{S}_{{\rm sw}}(f) & =\Bigl(\frac{f}{f_{{\rm sw}}}\Bigr)^{3}\biggl[\frac{7}{4+3\bigl(f/f_{{\rm sw}}\bigr)^{2}}\biggr]^{7/2}\,,\\
		f_{{\rm sw}} & =1.9\times10^{-7}\,\frac{1}{v_{w}}\Bigl(\frac{g_{\ast}(T_{{\rm reh}})}{100}\Bigr)^{1/6}\Bigl(\frac{T_{{\rm reh}}}{1\,{\rm GeV}}\Bigr)\Bigl(\frac{\beta}{H_{p}}\Bigr)\,{\rm Hz}\,.
	\end{align}
\end{enumerate}
where $f_{\phi}, f_{{\rm sw}}$ are peak frequencies,
and $H_p$ denotes the Hubble rate at the percolation temperature.
For the benchmark points considered here, the bubble collision contribution
is small compared with the sound wave contribution, particularly near the
peak frequency, we therefore use the sound wave spectrum to derive the exclusion
contour from the LVK data.

We tentatively set the suppression factor $\Upsilon$~\cite{Guo:2020grp,Xiao:2024rsj} to unity
given the uncertainty in the determination of the lifetime of sound waves~\cite{Hindmarsh:2017gnf,Ellis:2020awk}.
The upper limit on the gravitational wave amplitude shown in Fig.~\ref{fig:microscopic_parameter_classification_3d_95}
should therefore be interpreted as a constraint on the effective amplitude,
which absorbs the suppression factor $\Upsilon$.
%while the amplitudes of the benchmark points are higher than the actual case.
%For $\Upsilon<1$, the predicted amplitudes of the benchmark points would be correspondingly reduced,
%potentially weakening the inferred constraints on the microscopic model parameters.
The peak frequency of the sound wave contribution is approximately given by
\begin{equation}
f_{\rm sw}
\simeq
19~{\rm Hz}\,
\frac{1}{v_w}
\left(
\frac{g_\ast(T_{\rm reh})}{100}
\right)^{1/6}
\left(
\frac{T_{\rm reh}}{10^6~{\rm GeV}}
\right)
\left(
\frac{\beta/H_p}{100}
\right)\,.
\label{eq:U1fswScale}
\end{equation}
This scaling makes high-scale $U(1)$ phase transitions natural targets for ground-based gravitational wave interferometers.
For a transition with $T_{\rm reh}\sim10^6~{\rm GeV}$ and $\beta/H_p\sim100$,
the gravitational wave spectrum peaks near the LVK sensitivity band.

\subsection{Gauge-independent gravitational wave predictions}

\begin{figure}[t!]
    \centering
    \subfigure[$U(1)_x^{\rm NEQ}$: color-coded by $v_x$]{
        \includegraphics[width=0.48\textwidth]{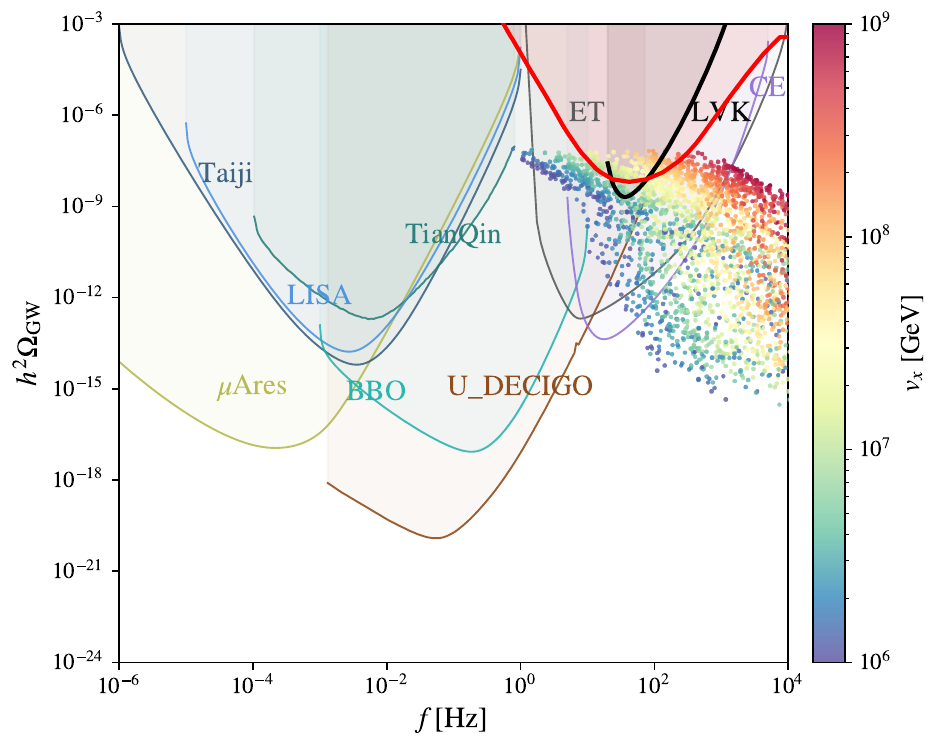}}
    \hfill
    \subfigure[$U(1)_x^{\rm NEQ}$: color-coded by $T_p/M_{A^\prime}$]{
        \includegraphics[width=0.48\textwidth]{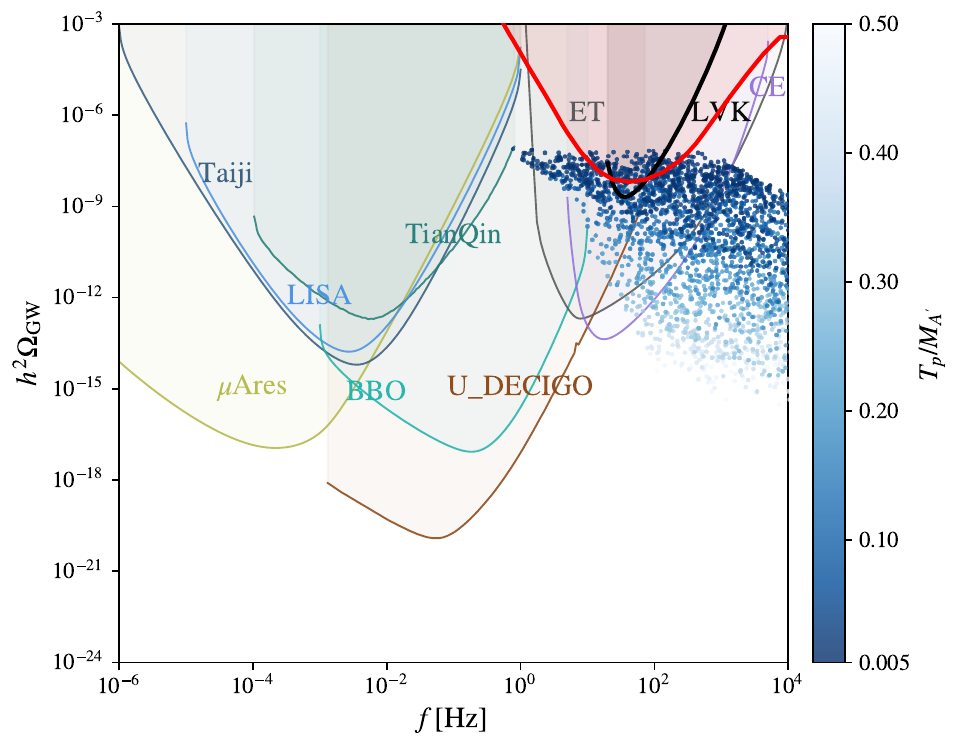}}\\[1ex]
    \subfigure[$U(1)_x^{\rm EQ}$: color-coded by $v_x$]{
        \includegraphics[width=0.48\textwidth]{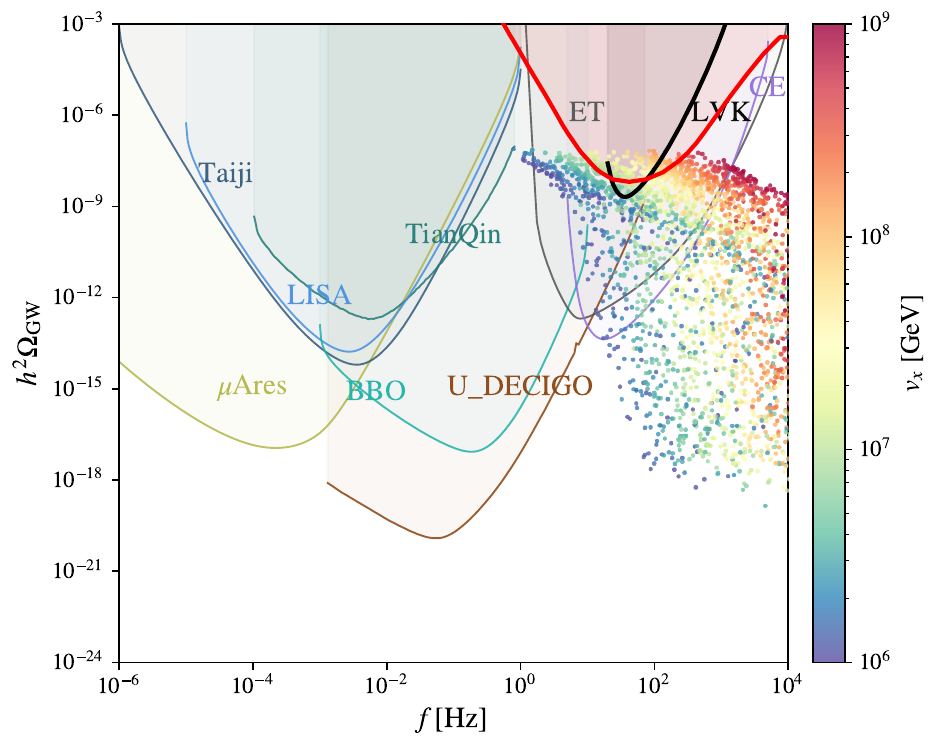}}
    \hfill
    \subfigure[$U(1)_x^{\rm EQ}$: color-coded by $T_p/M_{A^\prime}$]{
        \includegraphics[width=0.48\textwidth]{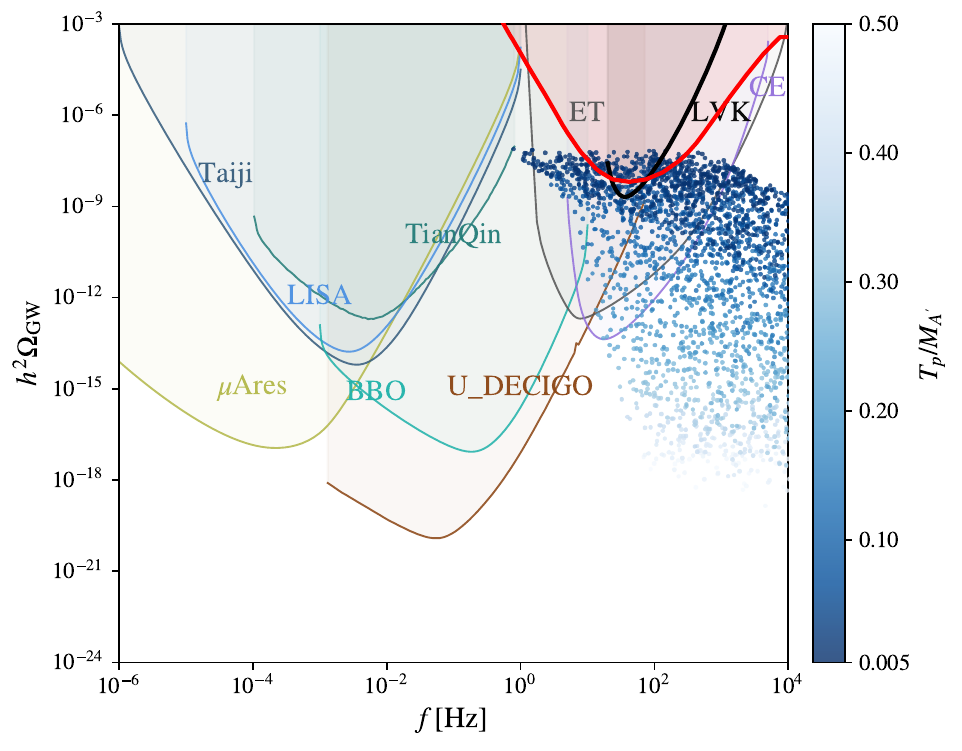}}
    \caption{
    Gauge-independent gravitational wave predictions for high-scale
    low-temperature phase transitions in the $U(1)_x$ model.
    The upper panels show results for a hidden sector thermally
    decoupled from the SM, while the lower panels correspond to
    thermal equilibrium with the SM.
    The left panels are color-coded by the symmetry breaking scale
    $v_x$, and the right panels by $T_p/M_{A^\prime}$.
    The colored regions denote the power-law integrated sensitivities~\cite{Thrane:2013oya} of current and future detectors, including Taiji~\cite{Ruan:2018tsw}, TianQin~\cite{TianQin:2015yph}, LISA~\cite{LISA:2017pwj}, $\mu$Ares~\cite{Sesana:2019vho}, BBO~\cite{Grojean:2006bp}, U$\_$DECIGO~\cite{Kuroyanagi:2014qaa}, ET~\cite{Punturo:2010zz}, and CE~\cite{LIGOScientific:2016wof}.
    The black curve labeled LVK shows the power-law integrated sensitivity derived
    from the O1--O4a data~\cite{LIGO-G2502630}.
    The red curve marks the boundary of the exclusion region at the 95\% credible level obtained in this work.}
    \label{Fig:U1xGIGW}
\end{figure}

\begin{figure}[t!]
    \centering
    \subfigure[$U(1)_x^{\rm NEQ}$: color-coded by $T_p/M_{A^\prime}$]{
        \includegraphics[width=0.48\textwidth]{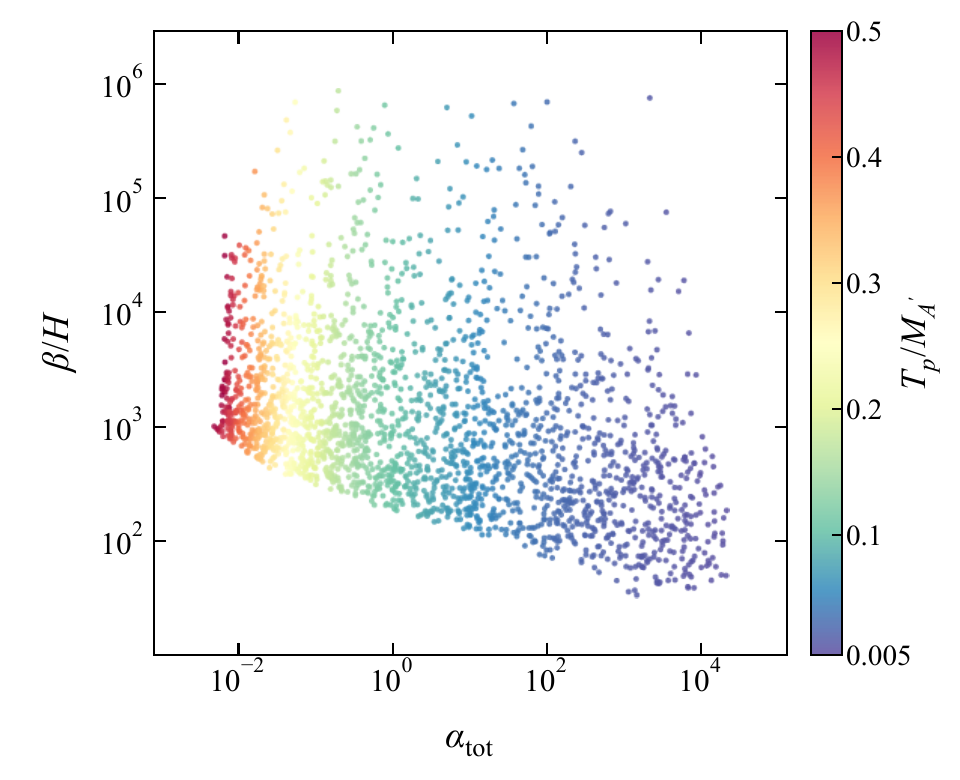}}
    \hfill
    \subfigure[$U(1)_x^{\rm NEQ}$: LIGO constraints]{
        \includegraphics[width=0.48\textwidth]{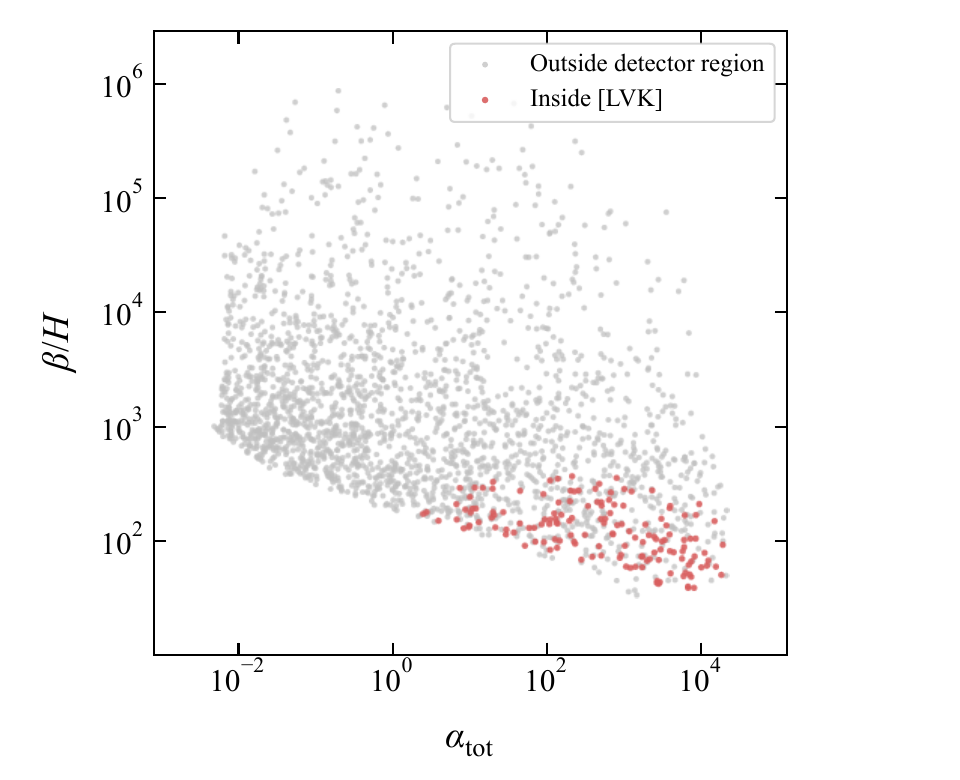}}\\[1ex]
    \subfigure[$U(1)_x^{\rm EQ}$: color-coded by $T_p/M_{A^\prime}$]{
        \includegraphics[width=0.48\textwidth]{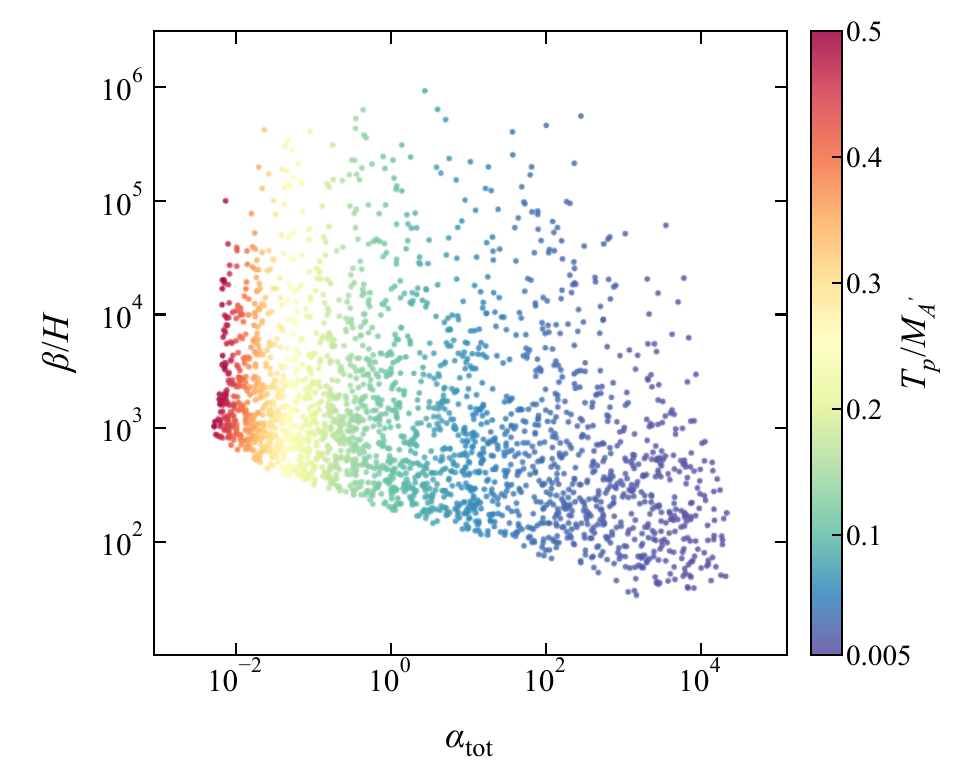}}
    \hfill
    \subfigure[$U(1)_x^{\rm EQ}$: LIGO constraints]{
        \includegraphics[width=0.48\textwidth]{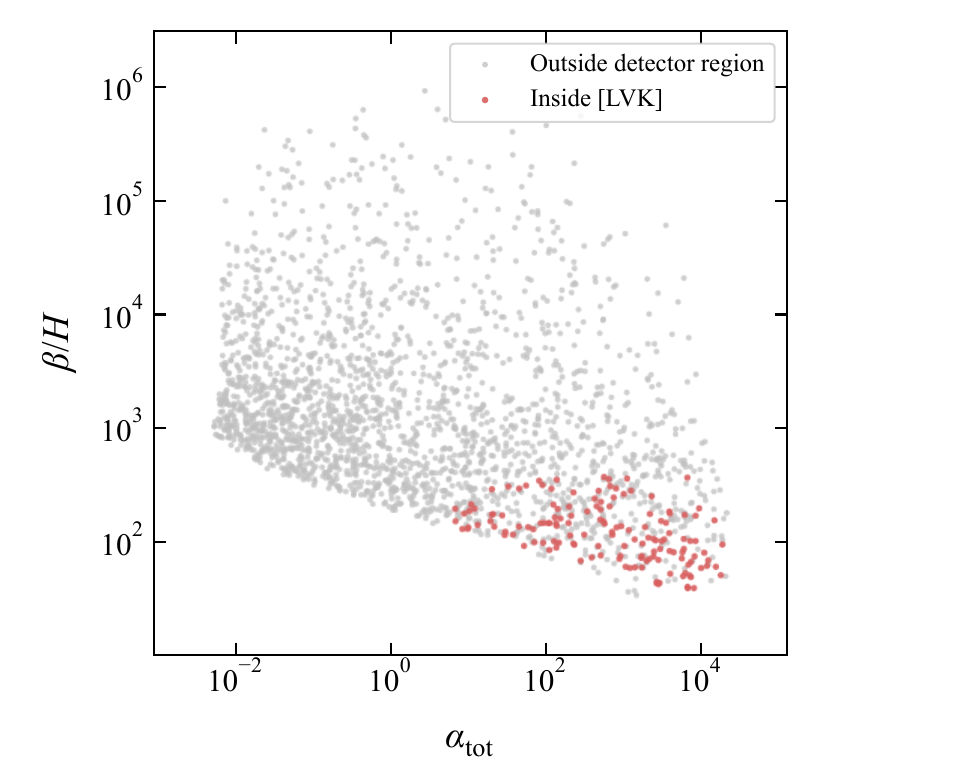}}
    \caption{
    High-scale low-temperature phase transitions in the $U(1)_x$
    model, shown in the $(\alpha_{\rm tot},\beta/H)$ plane using
    the gauge-independent formulation.
    The upper panels show results for a hidden sector thermally
    decoupled from the SM, while the lower panels correspond to
    thermal equilibrium with the SM.
    The left panels are color-coded by $T_p/M_{A^\prime}$,
    and the right panels highlight in red the benchmark points
    excluded at the 95\% credible level by our analysis of the LVK O1--O4a data.}
    \label{Fig:U1xGIAB}
\end{figure}

\begin{figure}[t!]
    \centering
    \subfigure[GW peak points: color-coded by $v_{B-L}$]{
        \includegraphics[width=0.48\textwidth]{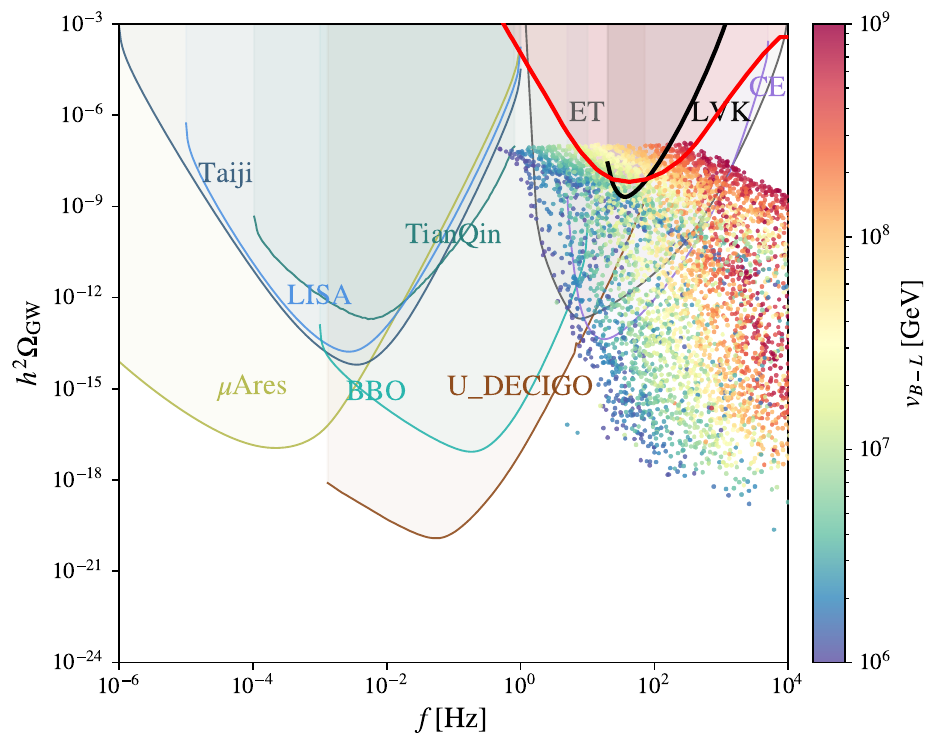}}
    \hfill
    \subfigure[GW peak points: color-coded by $T_p/M$]{
        \includegraphics[width=0.48\textwidth]{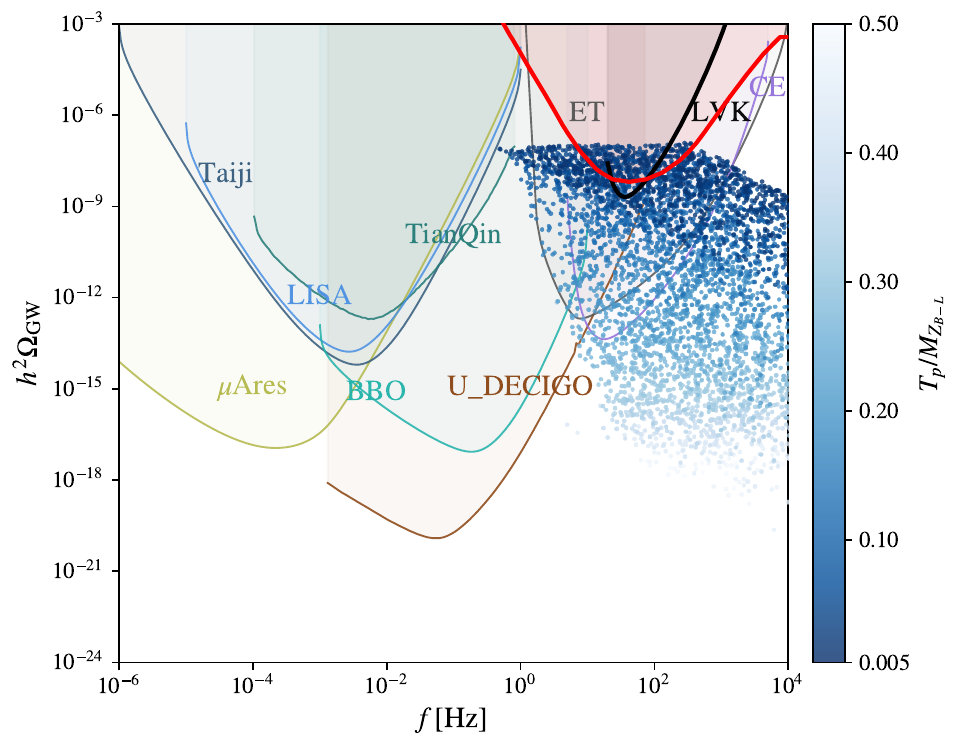}}\\[1ex]
    \subfigure[$(\alpha_{\rm tot},\beta/H)$: $T_p/M$]{
        \includegraphics[width=0.48\textwidth]{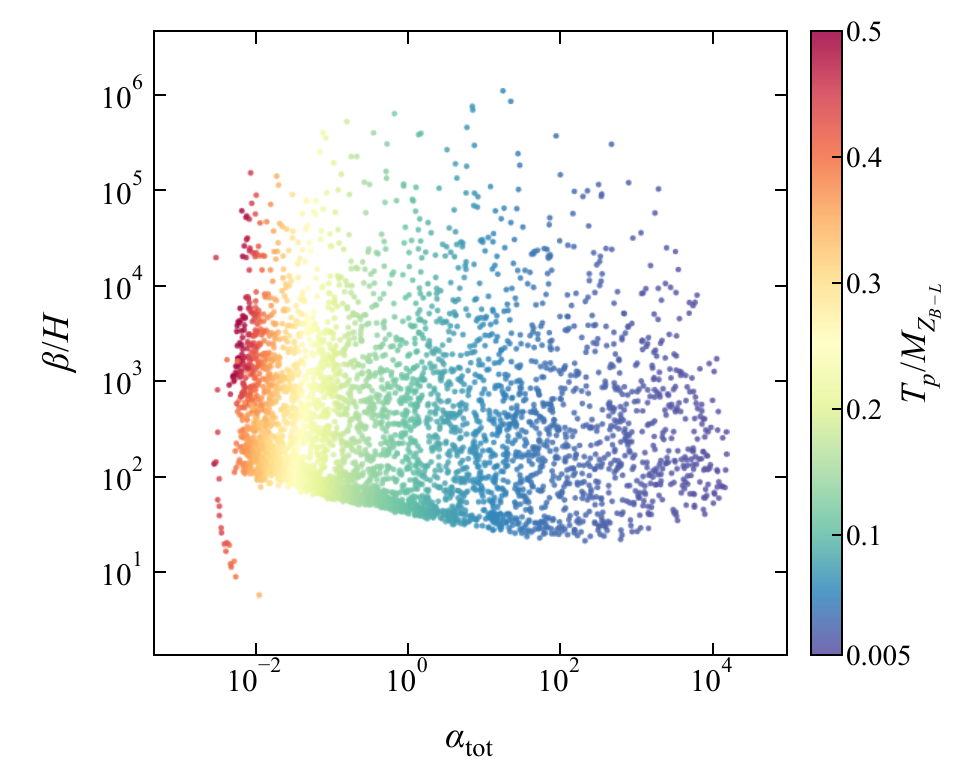}}
    \hfill
    \subfigure[$(\alpha_{\rm tot},\beta/H)$: LIGO constraints]{
        \includegraphics[width=0.48\textwidth]{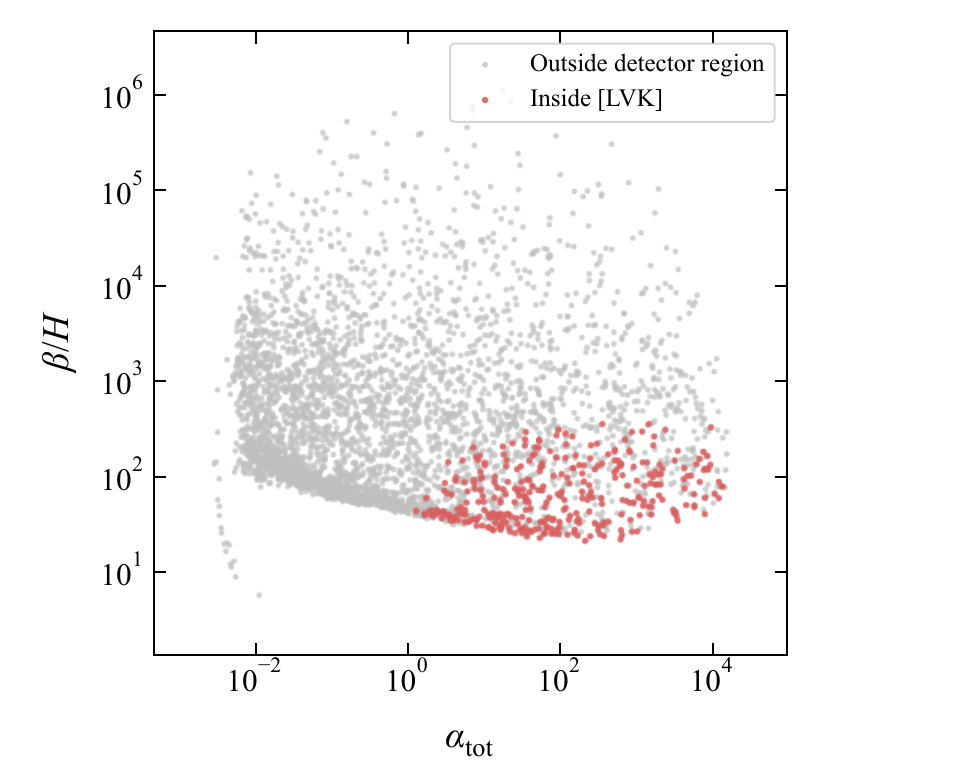}}
    \caption{
    Gauge-independent predictions for high-scale low-temperature
    phase transitions in the $U(1)_{B-L}$ model.
    The upper panels show the predicted peak amplitudes and frequencies of the gravitational wave signals,
    while the lower panels show the corresponding benchmarks in the $(\alpha_{\rm tot},\beta/H)$ plane.
    Panel (a) is color-coded by the symmetry breaking scale,
    and panels (b) and (c) by $T_p/M$, where $M$ denotes the $B-L$ gauge boson mass.
    In panels (a) and (b),
    the black curves labeled LVK in the upper panels show the
    power-law integrated sensitivity derived from the LVK O1--O4a data~\cite{LIGO-G2502630};
    and the red curve marks the boundary of the exclusion region at the 95\% credible level obtained in this work.
    Panel (d) highlights in red the $U(1)_{B-L}$ benchmark points excluded at the 95\% credible level in this work.}
    \label{Fig:BLGWAB}
\end{figure}

The gauge-independent predictions for low-temperature phase transitions
at high symmetry breaking scales in the $U(1)_x$ and $U(1)_{B-L}$
models are presented in Figs.~\ref{Fig:U1xGIGW}--\ref{Fig:BLGWAB}.
For the $U(1)_x$ model, we consider both a hidden sector thermally
decoupled from the SM and one in thermal equilibrium with the SM.
Fig.~\ref{Fig:U1xGIGW} shows the predicted peak amplitudes and frequencies of the gravitational wave signals,
while Fig.~\ref{Fig:U1xGIAB} presents the corresponding benchmarks in the
$(\alpha_{\rm tot},\beta/H)$ plane.
Fig.~\ref{Fig:BLGWAB} displays both sets of results for the $U(1)_{B-L}$ model.
The color coding illustrates how the symmetry breaking scale and
the percolation temperature relative to the gauge boson mass are related to the signal properties.

The black curve shows the power-law integrated sensitivity derived from
the LVK O1--O4a data~\cite{LIGO-G2502630}, while the red curve marks the
exclusion contour at the 95\% credible level obtained in this work from the same data.
The benchmark points in the light red region above the red curve correspond
to strong first-order phase transitions whose predicted gravitational wave
signals are \emph{excluded at the 95\% credible level} by our analysis of
the LVK O1--O4a data under the adopted priors. We highlight these benchmark
points in red in Fig.~\ref{Fig:U1xGIAB}(b,d) and Fig.~\ref{Fig:BLGWAB}(d).

%The black curve shows the power-law integrated sensitivity derived from the LVK O1--O4a data~\cite{LIGO-G2502630},  while the red curve shows the exclusion contour at the 95\% credible level obtained in this work from the same data. The region above the red curve is excluded at the 95\% credible level under the adopted priors. The benchmark points in the light red region correspond to strong first-order phase transitions whose predicted gravitational wave peaks lie above the red contour. These points are therefore excluded at the 95\% credible level under the adopted priors.

\begin{figure}[t!]
    \centering
    \subfigure[$U(1)_x^{\rm EQ}$]{
        \includegraphics[width=0.48\textwidth]{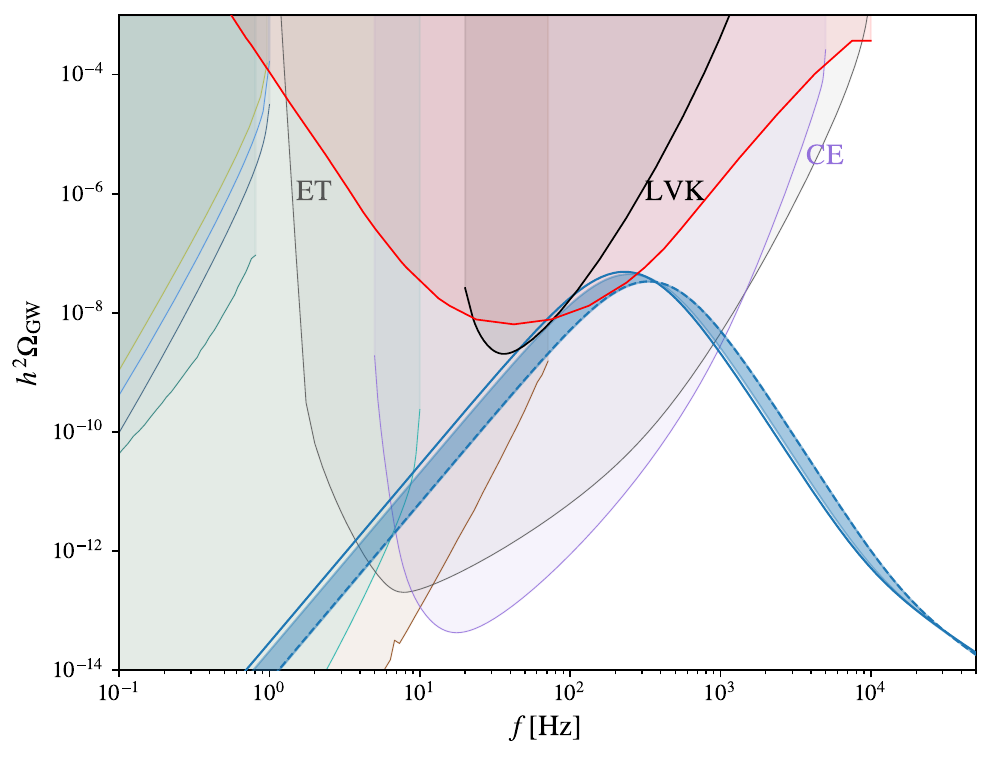}}\\[1ex]
    \subfigure[$U(1)_x^{\rm NEQ}$]{
        \includegraphics[width=0.48\textwidth]{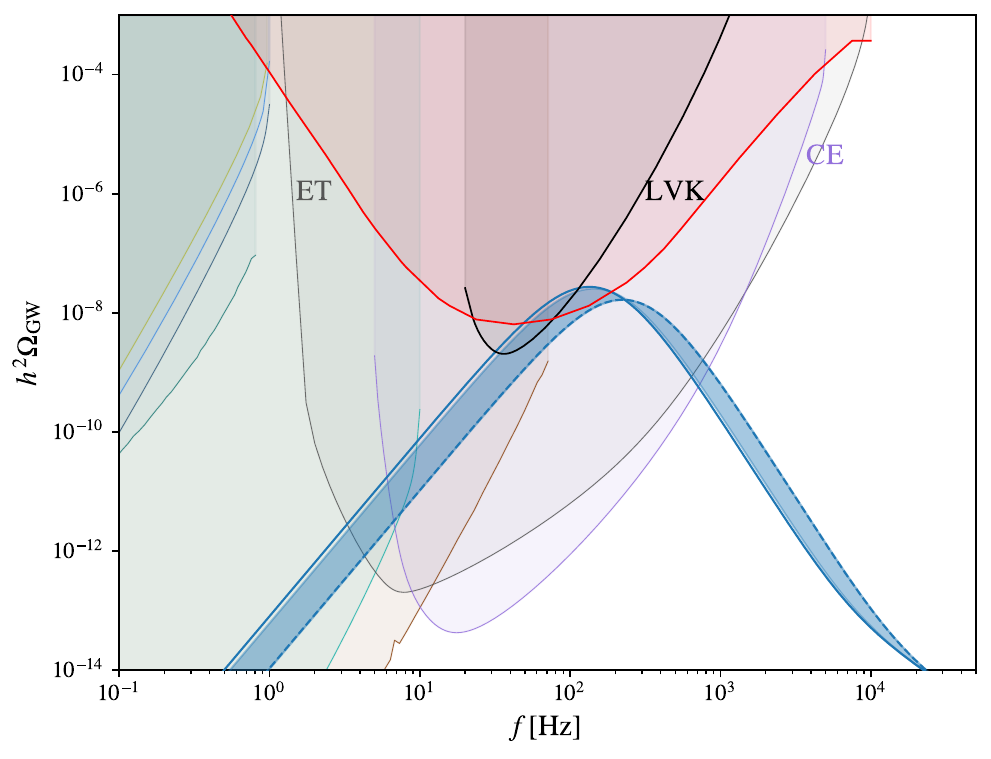}}
    \hfill
    \subfigure[$U(1)_{B-L}$]{
        \includegraphics[width=0.48\textwidth]{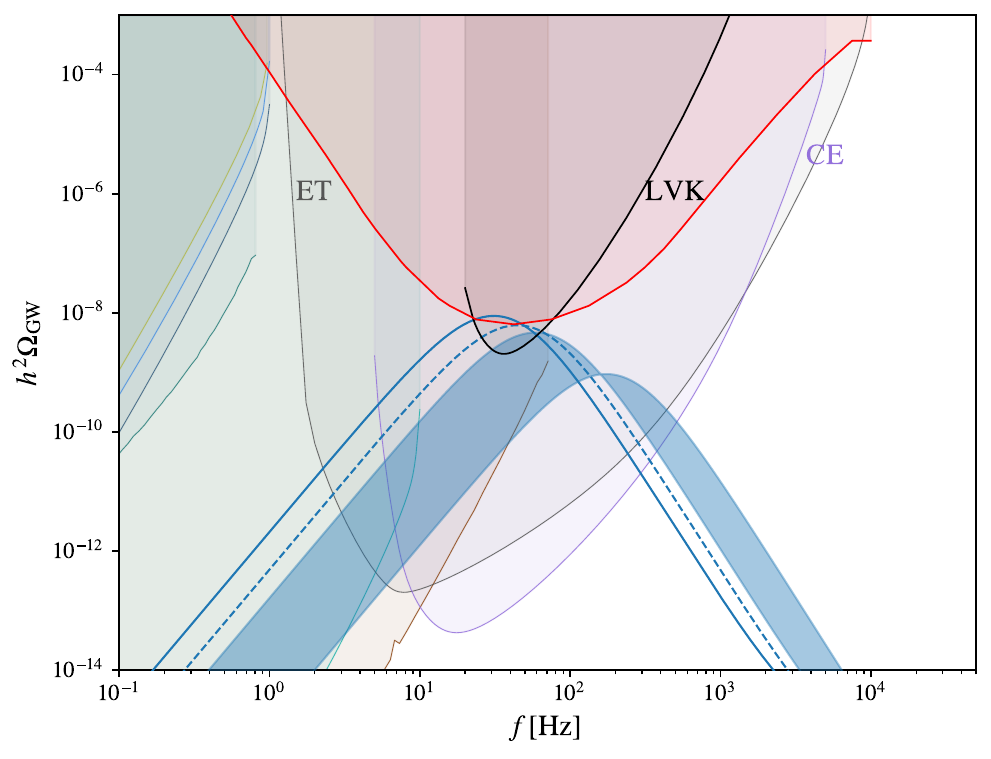}}
    \caption{Comparison of gauge-independent predictions and gauge-dependent results
for the gravitational wave spectra of three representative benchmarks
in the $U(1)_x^{\rm EQ}$, $U(1)_x^{\rm NEQ}$, and $U(1)_{B-L}$ models,
shown in panels (a), (b), and (c), respectively.
Solid blue curves show the predictions obtained using the low-temperature gauge-independent formulation.
Light blue bands span the gauge-dependent results for $\xi\in[0.1,1.5]$, while dashed blue curves show the Landau gauge results ($\xi=0$).
    The black curves labeled LVK in the upper panels show the
    power-law integrated sensitivity derived from the LVK O1--O4a data~\cite{LIGO-G2502630}.
    The red curve marks the boundary of the exclusion region at the 95\% credible level obtained in this work.}
    \label{Fig:GIGD}
\end{figure}

Fig.~\ref{Fig:GIGD} further illustrates the crucial role of the gauge-independent
formulation in high-scale supercooled phase transitions,
using three representative benchmarks corresponding to the
$U(1)_x^{\rm EQ}$, $U(1)_x^{\rm NEQ}$ and $U(1)_{B-L}$ models, respectively.
For all three benchmarks, the gauge-independent predictions are already
excluded by the LVK data at the $95\%$ credible level, while some of the
gauge-dependent predictions, especially those
obtained in Landau gauge commonly adopted in previous studies, remain unconstrained.
%whereas the gauge-independent prediction remains allowed by LVK data and provides a viable target for future detectors.
These benchmarks demonstrate that a gauge-independent formulation
is essential for interpreting gravitational wave searches and
drawing reliable conclusions about which models are excluded.

\begin{table}[t!]
    \centering
    \begin{tabular}{lccc}
        \hline\hline
        Model & $g_A$ & $v_A\;[\mathrm{GeV}]$ & $\lambda_A$ \\
        \hline
        $U(1)_x^{\rm EQ}$  & 0.6648 & $3.1954\times10^{8}$ & $1.0186\times10^{-6}$ \\
        $U(1)_x^{\rm NEQ}$ & 0.6139 & $1.1530\times10^{8}$ & $1.1003\times10^{-6}$ \\
        $U(1)_{B-L}$        & 0.2058 & $1.0312\times10^{7}$ & $1.7053\times10^{-6}$ \\
        \hline\hline
    \end{tabular}
    \caption{
    Parameters of the three representative benchmarks shown in
    Fig.~\ref{Fig:GIGD}.
    Here $g_A$, $v_A$, and $\lambda_A$ denote the gauge coupling,
    symmetry breaking vev, and scalar quartic coupling, respectively.
    The gauge-dependent spectra are evaluated over $\xi\in[0.1,1.5]$,
    with the Landau gauge results ($\xi=0$) shown separately.}
    \label{tab:GIGDbenchmarks}
\end{table}

\subsection{Important remarks on the high-scale phase transitions}

Low-scale phase transitions relevant to pulsar timing array signals and space-based gravitational wave detectors have been extensively studied in the literature. By contrast, phase transitions producing signals in the Hz--kHz frequency band have received comparatively less attention in recent years. In this subsection, we discuss several notable features of high-scale supercooled phase transitions.

For low-temperature transitions, which generally produce larger gravitational wave amplitudes than less supercooled transitions, our Monte Carlo scan reveals two notable features:
\begin{itemize}
\item In our scan, high-scale phase transitions in the $U(1)_A$ sector typically
percolate at smaller values of $T_p/M_X$ than the low-scale transitions studied in~\cite{Feng:2026iqo,Feng:2026pso}.
They are therefore ``colder'' in units of the gauge boson mass $M_X$,
although their absolute percolation temperatures can be large since $M_X$ depends on the symmetry breaking scale.
    The Higgs quartic couplings $\lambda_A$ for these strongly supercooled high-scale benchmark points are also smaller than those found in low-scale supercooled transitions.
\item The largest gravitational wave amplitudes from high-scale
transitions remain approximately independent of the symmetry breaking scale, as shown in Figs.~\ref{Fig:U1xGIGW}--\ref{Fig:BLGWAB}.
\end{itemize}
We now provide scaling arguments to explain these two observations.
For simplicity, in the following discussion, which applies to both the
$U(1)_x$ and $U(1)_{B-L}$ phase transitions, we denote the $U(1)_A$ model parameters by
\begin{equation}
v \equiv v_A\,,
\qquad
g \equiv g_Aq_A\,,
\qquad
\lambda \equiv \lambda_A\,,
\qquad
M \equiv m_A = g_A q_A v_A\,.
\end{equation}

\subsubsection{Stronger supercooling at high scales with lower $T_p/M$}
\label{sec:high_scale_colder}

%We first explain the scale dependence of $T_p/M$.
A notable feature of our Monte Carlo results is that high-scale low-temperature phase transitions generally occur at smaller values of $T_p/M$ than those found in the low-scale scans~\cite{Feng:2026iqo}.
Here we show that this behavior follows from the cosmological percolation condition.
The dimensionless finite-temperature dynamics is approximately invariant under an overall rescaling of $U(1)$ vev $v$, whereas the cosmological expansion introduces an explicit scale dependence through the ratio $v/M_{\rm Pl}$.

We first introduce the dimensionless variables
\begin{equation}
\varphi \equiv \frac{\phi}{v}\,,
\qquad
x \equiv \frac{T}{M}
=
\frac{T}{g v}\,. \label{eq:rescaling}
\end{equation}
For fixed dimensionless couplings, the finite-temperature effective potential can be written as
\begin{equation}
V_{\rm eff}(\phi,T)
=
v^4\,
\widehat V (\varphi\,,\,x\,;\,
g\,,\,\lambda\,,\,\cdots)\,,
\label{eq:Veff_dimensionless_highscale}
\end{equation}
where $\widehat V$ denotes the dimensionless effective potential expressed in terms of dimensionless variables and parameters.\footnote{This scaling form also includes the Coleman--Weinberg contribution, in which a typical logarithmic term reads
\begin{equation}
V_{\rm CW}(\phi)
\supset
m_i^4(\phi)
\ln\frac{m_i^2(\phi)}{\Lambda^2}\,.
\end{equation}
Choosing the renormalization scale proportional to $v$,
the logarithm has no explicit dependence on $v$.
Residual dependence on the absolute scale may still enter through the renormalization group running of the couplings,
while the explicit dimensional dependence of the potential is factored into $v^4$.}

To make the dependence of the phase transition dynamics on the symmetry breaking scale explicit,
we write the three-dimensional Euclidean action schematically as
\begin{equation}
S_3(T)
=
4\pi
\int_0^\infty {\rm d}r\,r^2
\left[
\frac{1}{2}
\left(\frac{{\rm d}\phi}{{\rm d}r}\right)^2
+\overline{V}_{\rm eff}\big(\phi(r), T\big)
%V_{\rm eff}(\phi,T)-V_{\rm eff}(0,T)
\right]\,.
\end{equation}
The following scaling analysis also applies to the gauge-independent formulation upon replacing this expression with Eq.~\eqref{eq:GIfullAction}. Defining
\begin{equation}
\hat r \equiv v\, r\,,
\end{equation}
and using Eq.~\eqref{eq:rescaling},
one obtains
\begin{equation}
S_3(T)
= v\,4\pi \int_0^\infty {\rm d}{\hat r}\,{\hat r}^2
\left[ \frac{1}{2}
\left(\frac{{\rm d}\varphi}{{\rm d}{\hat r}}\right)^2
+ \overline{\widehat{V}}_{\rm eff}(\varphi) \right]
\equiv v\,\widehat S_3
\left( x\,;\,g\,,\,\lambda\,,\,\cdots \right)\,,
\end{equation}
and thus the thermal bounce action becomes %the tunneling exponent becomes
\begin{equation}
\frac{S_3(T)}{T}
=
\frac{1}{x g}
\widehat S_3
\left( x\,;\,g\,,\,\lambda\,,\,\cdots \right)
\equiv
B\left( x\,;\,g\,,\,\lambda\,,\,\cdots \right)\,.
\label{eq:bounce_dimensionless_highscale}
\end{equation}
Hence, at fixed dimensionless couplings and fixed $x=T/M$,
\emph{the thermal tunneling exponent is approximately independent of the overall scale $v$}.

Using Eqs.~\eqref{eq:rescaling} and \eqref{eq:bounce_dimensionless_highscale},
the finite-temperature nucleation rate given by Eq.~\eqref{eq:ThermalTR} now reads
\begin{equation}
\Gamma(T)
=
v^4\,g^4 x^4
\left[
\frac{B(x)}{2\pi}
\right]^{3/2}
{\rm e}^{-B(x)}\equiv v^4\,\widehat\Gamma(x)\,.\label{eq:GammaRescale}
\end{equation}
The factor $[B(x)/(2\pi)]^{3/2}$ is dimensionless and thus does not modify the explicit $v^4$ scaling of the nucleation rate. It is nevertheless retained in $\widehat\Gamma(x)$ and in the numerical evaluation of the percolation dynamics.

The total energy density can also be written as
\begin{equation}
\rho_{\rm tot}(T)
=
v^4\,\widehat\rho(x)\,,
\label{eq:rho_dimensionless_highscale}
\end{equation}
which includes the radiation contribution
\begin{equation}
\rho_R(T)
\equiv
\frac{\pi^2}{30}g_*(T)T^4
=v^4\,
\frac{\pi^2}{30}
g_*(T)g^4x^4\,,
\end{equation}
and the vacuum energy contribution
\begin{equation}
\Delta V
\equiv
v^4\,\epsilon_V\,,
\end{equation}
with
\begin{equation}
\epsilon_V
=
{\cal O}(\lambda)
+
{\cal O}\left(
\frac{g^4}{16\pi^2}
\right)
+\cdots.
\end{equation}
Here $\epsilon_V$ includes both the tree-level and Coleman--Weinberg contributions to the vacuum-energy difference.
The scaling relations below hold in the scale-covariant limit at fixed dimensionless couplings and particle content.
Residual dependence on the absolute scale may arise from renormalization group running and changes in $g_*(T)$ across particle thresholds.

Using the Friedmann equation, the Hubble rate can be written as
\begin{equation}
H(T)
=
\frac{v^2}{M_{\rm Pl}}
\widehat H(x)\,,
\qquad
\widehat H(x)
\equiv
\sqrt{\frac{\widehat\rho(x)}{3}}\,,
\label{eq:H_dimensionless_highscale}
\end{equation}
where $M_{\rm Pl}$ is the reduced Planck mass.
Equations~\eqref{eq:GammaRescale} and \eqref{eq:H_dimensionless_highscale} imply that,
at fixed $x$ and fixed dimensionless couplings,
\begin{equation}
\frac{\Gamma}{H^4}
=
\left(
\frac{M_{\rm Pl}}{v}
\right)^4
\frac{\widehat\Gamma(x)}
{\widehat H^4(x)}\,,
\label{eq:Gamma_over_H4_scaling}
\end{equation}
and thus ${\Gamma}/{H^4}$ is proportional to ${M^4_{\rm Pl}}/{v^4}$.
%\begin{equation}
%\frac{\Gamma}{H^4}
%\propto
%\left(
%\frac{M_{\rm Pl}}{v}
%\right)^4 \,. \label{Gamma_over_H4}
%\end{equation}
Hence, at the same dimensionless temperature $x = T/M$, the dimensionless ratio $\Gamma/H^4$, which approximately measures the number of bubbles nucleated within one Hubble volume during one Hubble time, is \emph{smaller for a high-scale transition} than for a low-scale transition.

Recalling the false vacuum probability given in Eqs.~\eqref{eq:false_vacuum_fraction} and~\eqref{eq:percolation_I},
and assuming adiabatic cooling and an approximately constant effective number of
entropy degrees of freedom over the relevant temperature range,
we write the percolation exponent as
\begin{equation}
I(x)
=
\left(\frac{M_{\rm Pl}}{v}\right)^4
\widehat I(x)\,,
\label{eq:I_temperature_scaling}
\end{equation}
where the rescaled percolation exponent is
\begin{equation}
\widehat I(x)
=
\frac{4\pi}{3}
\int_x^{x_c}
\frac{{\rm d}x'\,\widehat\Gamma(x')}
     {x'^4\widehat H(x')}
\left[
\int_x^{x'}
\frac{v_w\,{\rm d}\widetilde x}
     {\widehat H(\widetilde x)}
\right]^3\,,
\label{eq:Ihat_temperature}
\end{equation}
with $x_c\equiv T_c/M$ is the rescaled critical temperature.
The function $\widehat I(x)$ depends only on the dimensionless potential, the complete dimensionless nucleation rate, the wall velocity, and the dimensionless cosmological background. A smaller value of $I(x)$ corresponds to a larger fraction of the Universe remaining in the false vacuum. Therefore at fixed $x=T/M$, increasing $v$ decreases the accumulated bubble coverage.
%Therefore, at fixed $x=T/M$ and fixed dimensionless couplings, increasing $v_x$ corresponds to a high-scale transition with less accumulated bubble coverage, which must consequently cool to a smaller value of $T/M$ before satisfying the percolation condition.

The percolation temperature is defined by Eq.~\eqref{eq:percolation_condition}, giving rise to
\begin{equation}
I(T_p)\equiv I_p=-\ln0.7\simeq0.36\,.
\end{equation}
Defining $x_p\equiv {T_p}/{M}$,
at the percolation temperature Eq.~\eqref{eq:I_temperature_scaling} gives
\begin{equation}
I_p
=\left(
\frac{M_{\rm Pl}}{v}
\right)^4
\widehat I(x_p)\,.\label{eq:Ihat_percolation_temperature}
\end{equation}
After imposing percolation, the false vacuum probability can be written as
\begin{equation}
P_f(x')
=\exp[-I(x')]
=\exp\left[
-I_p
\frac{\widehat I(x')}
{\widehat I(x_p)}
\right]\,.
\label{eq:Pf_dimensionless_percolation}
\end{equation}
Thus, $P_f(x')$ also contains no remaining explicit dependence on $v$.

Consider two transitions with the same dimensionless couplings and particle content, but different symmetry breaking scales,
\begin{equation}
v_H>v_L\,,
\end{equation}
where the subscripts $H$ and $L$ denote the high- and low-scale cases, respectively.
Eq.~\eqref{eq:Ihat_percolation_temperature} then requires
\begin{equation}
\widehat I(x_{p,H})
>
\widehat I(x_{p,L})\,.
\end{equation}
Differentiating $\widehat I(x)$ with respect to $x$, we find ${{\rm d}\widehat I}/{{\rm d}x}<0$.
The larger value of $\widehat I$ thus required for the high-scale transition is reached only at a smaller dimensionless temperature, implying
\begin{equation}
x_{p,H}<x_{p,L}\,.
\end{equation}
Therefore, assuming the same dimensionless couplings and particle content,
such that the dimensionless thermal evolution is approximately unchanged when $v$ is varied, we arrive at
\begin{equation}
\boxed{
\left(
\frac{T_p}{M}
\right)_{\rm high\ scale}
<
\left(
\frac{T_p}{M}
\right)_{\rm low\ scale}}
\label{eq:TpM_temperature_derivation}
\end{equation}
for otherwise identical transitions that differ only in the overall symmetry breaking scale.
Variations in $g_*(T)$ and $g_{*s}(T)$, as well as renormalization group running across widely separated scales, modify the dimensionless function $\widehat I(x)$ but do not alter the leading scale dependence in the approximately scale-covariant limit.

For the transition to complete through thermal bubble nucleation,
it must end before the metastable minimum at the origin disappears,
\begin{equation}
T_p\gtrsim T_{\rm end}\gtrsim T_0\,, \label{eq:supercoolT}
\end{equation}
where $T_0$ is the spinodal temperature at which the effective Higgs mass squared at the origin vanishes.
Since increasing $v$ requires a smaller $T_p/M$ for percolation,
successful high-scale transitions consequently favor parameter points with a smaller $T_0/M$.

Near the origin, the finite-temperature mass squared is
\begin{equation}
m_\phi^2(T)
\equiv
\left.
\frac{\partial^2V_{\rm eff}(\phi,T)}
{\partial\phi^2}
\right|_{\phi=0}
\simeq
-\mu^2+c_T T^2\,,
\end{equation}
where $\mu^2$ is the tree-level mass parameter and $c_T T^2$ is the thermal mass correction.
The spinodal condition $m_\phi^2(T_0)=0$ determines the spinodal temperature as
%\begin{equation}
%m_\phi^2(T_0)=0\,,
%\end{equation}
%which gives
\begin{equation}
T_0^2
=
{\mu^2}/{c_T}\,.
\end{equation}
Using the tree-level relation $\mu^2\simeq\lambda v^2$, one obtains
\begin{equation}
\frac{T_0}{M}
\simeq
\frac{1}{g}
\sqrt{\frac{\lambda}{c_T}}
\sim \frac{\sqrt{\lambda}}{g^2}\,,\label{eq:T0Mtrend}
\end{equation}
for a gauge-dominated thermal mass, $c_T\sim g^2$.
Therefore, at fixed $g$, the smaller $T_0/M$ required for successful high-scale transitions favors smaller values of $\lambda$.

\subsubsection{Approximate scale independence of the maximal gravitational wave amplitude}
\label{subsec:GW_upper_envelope}

Another notable feature of the full scan is that the largest gravitational wave amplitudes remain approximately constant
over a broad range of peak frequencies, from approximately $10^{-7}$ to $10^3~{\rm Hz}$.

Although many of the transitions are strongly supercooled, their gravitational wave signals are generally dominated by sound waves. The present-day sound wave peak amplitude scales schematically as
\begin{equation}
\Omega_{\rm sw}^{\rm peak}h^2
\propto
\left(
\frac{100}{g_\ast}
\right)^{1/3}
\left(
\frac{H_\ast}{\beta}
\right)
\left(
\frac{\kappa_{\rm sw}\alpha_{\rm tot}}{1+\alpha_{\rm tot}}
\right)^2\,,
\label{eq:Omega_sound_beta}
\end{equation}
where $\kappa_{\rm sw}$ is the fraction of the released energy transferred to bulk fluid motion.
The bubble-wall velocity satisfies $v_w\simeq1$ for the supercooled transitions considered here.
%The finite lifetime suppression factor of the acoustic source is not displayed in Eq.~\eqref{eq:Omega_sound_beta}, since it does not alter the scaling argument below.

Eq.~\eqref{eq:Omega_sound_beta} contains no explicit dependence on the symmetry breaking scale $v$. Its dependence on the transition scale enters indirectly through $g_\ast$, $\beta/H_\ast$, $\alpha_{\rm tot}$, and $\kappa_{\rm sw}$. Strongly supercooled phase transitions generally satisfy $\alpha_{\rm tot} \gg 1$, and hence
\begin{equation}
\frac{\alpha_{\rm tot}}{1+\alpha_{\rm tot}}
\simeq 1\,.
\label{eq:alpha_saturation_GW}
\end{equation}
For the benchmarks with the largest gravitational wave amplitudes, $\kappa_{\rm sw}$ also varies only mildly.
The remaining principal quantity controlling the amplitude is therefore the effective inverse duration $\beta/H_\ast$.

We now examine the scale dependence of the effective inverse duration obtained from the mean bubble separation $R_\ast$. The mean bubble separation is calculated directly from the full bubble distribution, and the corresponding effective inverse duration is defined through Eq.~\eqref{eq:beta_eff_Rstar}.
Using the definition of the physical bubble number density at percolation in Eq.~\eqref{eq:nb_Tp}, together with the dimensionless variables introduced in Eqs.~\eqref{eq:rescaling}, \eqref{eq:GammaRescale}, and \eqref{eq:H_dimensionless_highscale}, one obtains
\begin{equation}
n_b(T_p)
=
M_{\rm Pl} v^2\,x_p^3\,
\widehat{\mathcal J}(x_p)\,,
\label{eq:nb_dimensionless}
\end{equation}
where the dimensionless integral $\widehat{\mathcal J}$ is defined as
\begin{equation}
\widehat{\mathcal J}(x_p)
\equiv
\int_{x_p}^{x_c}{\rm d}x'\,
\frac{
\widehat{\Gamma}(x')P_f(x')
}{
x'^4\,\widehat H(x')
}\,.
\label{eq:Jhat_definition}
\end{equation}

The bubble number density in Hubble units can therefore be written as
\begin{equation}
\frac{n_b(T_p)}{H_p^3}
=
\left(
\frac{M_{\rm Pl}}{v}
\right)^4
\frac{
x_p^3\,\widehat{\mathcal J}(x_p)
}{
\widehat H(x_p)^3
}\,.
\label{eq:nb_H3_before_percolation}
\end{equation}
At first sight, this quantity contains a strong explicit dependence on $v$.
However, this dependence is eliminated once the percolation condition is imposed.
As shown in Eq.~\eqref{eq:Pf_dimensionless_percolation}, after imposing the percolation condition, the false vacuum probability $P_f$ appearing in Eq.~\eqref{eq:Jhat_definition} contains no remaining explicit dependence on $v$.

Substituting Eq.~\eqref{eq:Ihat_percolation_temperature} into Eq.~\eqref{eq:nb_H3_before_percolation}, one obtains
\begin{equation}
\frac{n_b(T_p)}{H_p^3}
=
I_p\,
\frac{
x_p^3\,\widehat{\mathcal J}(x_p)
}{
\widehat H(x_p)^3\,\widehat I(x_p)
}\,,
\label{eq:nb_H3_dimensionless}
\end{equation}
in which the explicit dependence on the symmetry-breaking scale cancels. The bubble number density in Hubble units thus depends only on $x_p$ and the dimensionless transition dynamics.

Using Eqs.~\eqref{eq:HRstar_nb} and \eqref{eq:beta_eff_Rstar}, the effective inverse duration becomes
\begin{equation}
\frac{\beta_{\rm eff}}{H_p}
=
(8\pi)^{1/3}\,v_w
\left[
I_p\,
\frac{
x_p^3\,\widehat{\mathcal J}(x_p)
}{
\widehat H(x_p)^3\,\widehat I(x_p)
}
\right]^{1/3}\,,
\label{eq:beta_dimensionless_percolation}
\end{equation}
which contains no explicit dependence on the symmetry breaking scale $v$. Nevertheless, $\beta_{\rm eff}/H_p$ need not be constant, since $x_p$ and the dimensionless functions in Eq.~\eqref{eq:beta_dimensionless_percolation} can still vary with the microscopic parameters and the transition history.

Our scan shows that the benchmarks with the largest gravitational wave amplitudes typically satisfy
\begin{equation}
\frac{\beta_{\rm eff}}{H_p}
\sim 20\,,
\label{eq:max_betaH_constant}
\end{equation}
over the broad peak frequency range from approximately $10^{-7}$ to $10^3~{\rm Hz}$.
This indicates that the expression in square brackets in Eq.~\eqref{eq:beta_dimensionless_percolation} remains approximately
constant for the benchmarks with the largest gravitational wave amplitudes.

Although $x_p$ itself varies across the scan, as discussed in Section~\ref{sec:high_scale_colder}, the explicit dependence on $x_p^3$ is largely compensated by the implicit $x_p$ dependence of $\widehat{\mathcal J}(x_p)$, $\widehat I(x_p)$, and $\widehat H(x_p)$.
This does not imply that the individual dimensionless functions
are insensitive to $x_p$; rather, their combined contribution varies only mildly among these benchmarks.
The value in Eq.~\eqref{eq:max_betaH_constant} is therefore an empirical feature of the transitions selected by the scan, rather than a universal theoretical lower bound on $\beta/H_\ast$.

For the rapidly reheated transitions considered here, $H_p\simeq H_\ast$, and we henceforth denote the effective inverse duration simply by $\beta/H_\ast$. Combining the approximately constant value of $\beta/H_\ast$ with the saturation in Eq.~\eqref{eq:alpha_saturation_GW} and the mild variation of $\kappa_{\rm sw}$ gives
\begin{equation}
\Omega_{\rm sw}^{\rm max}h^2
\simeq
{\rm const}
\label{eq:Omega_envelope_constant}\,,
\end{equation}
within each regime in which $g_\ast$ remains approximately unchanged.\footnote{
Below approximately $10^{-5}~{\rm Hz}$, the largest gravitational wave amplitudes increase moderately,
reflecting the decrease in $g_\ast$ from approximately $100$ to $10$.
Holding the remaining factors in Eq.~\eqref{eq:Omega_sound_beta} fixed, this gives
\begin{equation}
\frac{
\Omega_{\rm sw,0}^{\rm max}(g_\ast\simeq10)
}{
\Omega_{\rm sw,0}^{\rm max}(g_\ast\simeq100)
}
\simeq
\left(
\frac{100}{10}
\right)^{1/3}
\simeq
2.2\,.
\label{eq:gstar_envelope_shift}
\end{equation}
The largest gravitational wave amplitudes therefore remain approximately constant within each regime in which $g_\ast$
varies only mildly, but shift when the number of relativistic degrees of freedom changes appreciably.}

The peak frequency, by contrast, retains its sensitivity to the absolute transition scale. It scales as
\begin{equation}
f_{\rm sw,0}
\propto
\left(
\frac{\beta}{H_\ast}
\right)
\frac{T_{\rm reh}}{v_w}\,
g_\ast^{1/6}\,,
\label{eq:f_sound_beta}
\end{equation}
where $T_{\rm reh}$ is the reheating temperature for a strongly supercooled transition,
controlling the subsequent cosmological redshift. Using
\begin{equation}
\frac{\pi^2}{30}\,g_\ast T_{\rm reh}^4
\simeq
\Delta V
=
\epsilon_V\,v^4\,,
\end{equation}
one obtains
\begin{equation}
T_{\rm reh}
\simeq
\left(
\frac{30\epsilon_V}{\pi^2g_\ast}
\right)^{1/4}
v\,,
\end{equation}
and hence
\begin{equation}
f_{\rm sw}
\propto
\left(
\frac{\beta}{H_\ast}
\right)
\frac{\epsilon_V^{1/4}}{v_w}
g_\ast^{-1/12}\times
v\,.
\label{eq:f_vx_beta}
\end{equation}
For the benchmarks with the largest gravitational wave amplitudes,
$\beta/H_\ast$, $\epsilon_V$, and $v_w$ vary only moderately, while the peak frequency depends only weakly on $g_\ast$.
Increasing $v$ therefore shifts the signal mainly toward higher frequencies without significantly changing its maximal amplitude:
\begin{equation}
\boxed{
v\uparrow
\quad\Longrightarrow\quad
f_{\rm sw}\uparrow\,,
\qquad\quad
\Omega_{\rm sw}^{\rm max}h^2
\simeq
{\rm const}}
%\quad
%\text{within approximately constant $g_\ast$ regime}\,.
\label{eq:GW_envelope_scaling}
\end{equation}
within a regime in which $g_\ast$ remains approximately constant.

\section{LVK data constraints on high-scale gauged $U(1)$ sectors}
\label{Sec:U1LIGO}
\subsection{Methods}
\label{Sec:Methods}

Following~\cite{Allen:1997ad}, we employ the cross-correlation method to distinguish a correlated GWB signal from uncorrelated detector noise. Using a pair of independent, time-coincident strain data streams, we construct the point-estimate spectrum $\hat{C}_{IJ}(t;f)$ for baseline $IJ$ and a time segment centered at $t$:
\begin{equation}
    \hat{C}_{IJ}(t;f)
    =
    \frac{\operatorname{Re}[C_{IJ}(t;f)]}
    {\gamma_{IJ}(f)S_0(f)}\,,
    \label{eq:point_estimator}
\end{equation}
where $C_{IJ}(t;f)$ is the cross-spectral density (CSD) calculated from the Fourier transforms of the time-domain strain data $s_I(\tau)$ and $s_J(\tau)$ from detectors $I$ and $J$, respectively, over a time duration $T$ centered at time $t$:
\begin{equation}
    C_{IJ}(t;f)
    =
    \frac{2}{T}
    \tilde{s}_I^{*}(t;f)\tilde{s}_J(t;f)\,.
    \label{eq:cross_spectral_density}
\end{equation}
$\gamma_{IJ}(f)$ is the normalized overlap reduction function (ORF)~\cite{Romano:2016dpx,Finn:2008vh} for the baseline $IJ$, and $S_0(f)$ is given by $S_0(f) = (3H_0^2)/(10\pi^2f^3)$ where $H_0$ is the Hubble constant.
We define $h\equiv H_0/(100\,{\rm km\,s^{-1}\,Mpc^{-1}})$.
The theoretical spectra are expressed as $h^2\Omega_{\rm GW}$,
whereas the likelihood uses $\Omega_{\rm GW}$.
We therefore divide the theoretical amplitudes by $h^2$ before comparison,
using the same $H_0$ convention as the cross-correlation spectra.

According to~\cite{Romano:2016dpx}, in the weak-signal limit, the variance of the point-estimate spectrum given by Eq.~\eqref{eq:point_estimator} can be approximated as:
\begin{equation}
\sigma^2_{IJ}(t;f)
=
\frac{1}{2T\Delta f}
\frac{P_I(t;f)P_J(t;f)}
{\gamma_{IJ}^2(f)S_0^2(f)}\,,
\label{eq:variance}
\end{equation}
where $P_I(t;f)$ and $P_J(t;f)$ are the one-sided power spectral densities (PSDs) in the detectors $I$ and $J$, respectively, and $\Delta f$ is the frequency resolution.

For each baseline $IJ$, the point-estimate spectra from different time segments are combined using inverse-variance weighting:
\begin{equation}
    \hat{C}_{IJ}(f)
    =
    \frac{
        \sum_t \hat{C}_{IJ}(t;f)\sigma_{IJ}^{-2}(t;f)
    }{
        \sum_t \sigma_{IJ}^{-2}(t;f)
    }\,,
    \label{eq:time_combined_estimator}
\end{equation}
with the corresponding combined variance spectrum:
\begin{equation}
    \sigma_{IJ}^{-2}(f)
    =
    \sum_t \sigma_{IJ}^{-2}(t;f)\,.
    \label{eq:time_combined_variance}
\end{equation}
We use the O1--O4a data, where the corresponding cross-correlation spectra
$\hat{C}_{IJ}(f)$ and their standard deviations $\sigma_{IJ}(f)$ are publicly
available in the LVK data release for the isotropic background search~\cite{LIGO-G2502630,Virgo:2025aai}.
To constrain the parameters of the GWB model, we perform Bayesian inference using the signal-parameter-dependent part of the likelihood function given by~\cite{Allen:1997ad,Mandic:2012pj}:
\begin{equation}
p(\hat{C}_{IJ}(f_k)|\mathbf{\Theta})
\propto
\exp\left[
-\frac{1}{2}
\sum_{IJ}\sum_k
\frac{
\left[
\hat{C}_{IJ}(f_k)
-
\Omega_{\rm M}(f_k|\mathbf{\Theta})
\right]^2
}{
\sigma_{IJ}^2(f_k)
}
\right]\,,
\label{eq:likelihood}
\end{equation}
where $\Omega_{\rm M}(f_k|\mathbf{\Theta})$ describes the GWB model parameterized by the set of parameters $\mathbf{\Theta}$. We model the total GWB as the combination of the sound wave component and an unresolved compact-binary-coalescences (CBCs) background defined by a power-law with an index of $2/3$ and a reference frequency of $25$ Hz~\cite{KAGRA:2021kbb}:
\begin{equation}
\Omega_{\rm GW}(f)
=
\Omega_{\rm sw,peak}\mathcal{S}_{\rm sw}(f)
+
\Omega_{\rm CBC,25}
({f}/{25\,{\rm Hz}})^{2/3}\,,
\label{eq:combined_GWB_model}
\end{equation}
with $\mathbf{\Theta}=\{\Omega_{\rm sw,peak},f_{\rm sw},\Omega_{\rm CBC,25}\}$. In Table~\ref{tab:priors}, we summarize the priors we used for Bayesian inference in this work.
The upper bound on $\Omega_{\rm sw,peak}$ ensures that the
integrated sound wave energy density does not exceed the present critical density.
In this work, we use the publicly available package \texttt{pygwb}~\cite{Renzini:2023qtj} to perform Bayesian inference on the GWB model parameters.

\begin{table}[H]
\centering
%\refstepcounter{table}
\begin{tabular}{ll}
\hline\hline
Parameter & Prior  \\
\hline
$\Omega_{\rm sw,peak}$ & Log10Uniform$(10^{-13}, 10^{-0.163})$ \\
$f_{\rm sw}$ & Log10Uniform$(0.1, 1\times10^4)$~Hz \\
$\Omega_{\rm CBC,25}$ & Log10Uniform$(10^{-13}, 10^{-6})$ \\
\hline\hline
\end{tabular}
\caption{Prior distributions used for Bayesian inference in this work.}
%\par\smallskip
%\begin{minipage}{0.8\textwidth}
%\small\raggedright
%\caption{Prior distributions used for Bayesian inference in this work.}
%\textit{Table1:} Prior distributions used for Bayesian inference in this work.
%\end{minipage}
\label{tab:priors}
\end{table}

\subsection{Results}

\begin{figure}[H]
    \centering
    \includegraphics[width=0.64\textwidth]
    {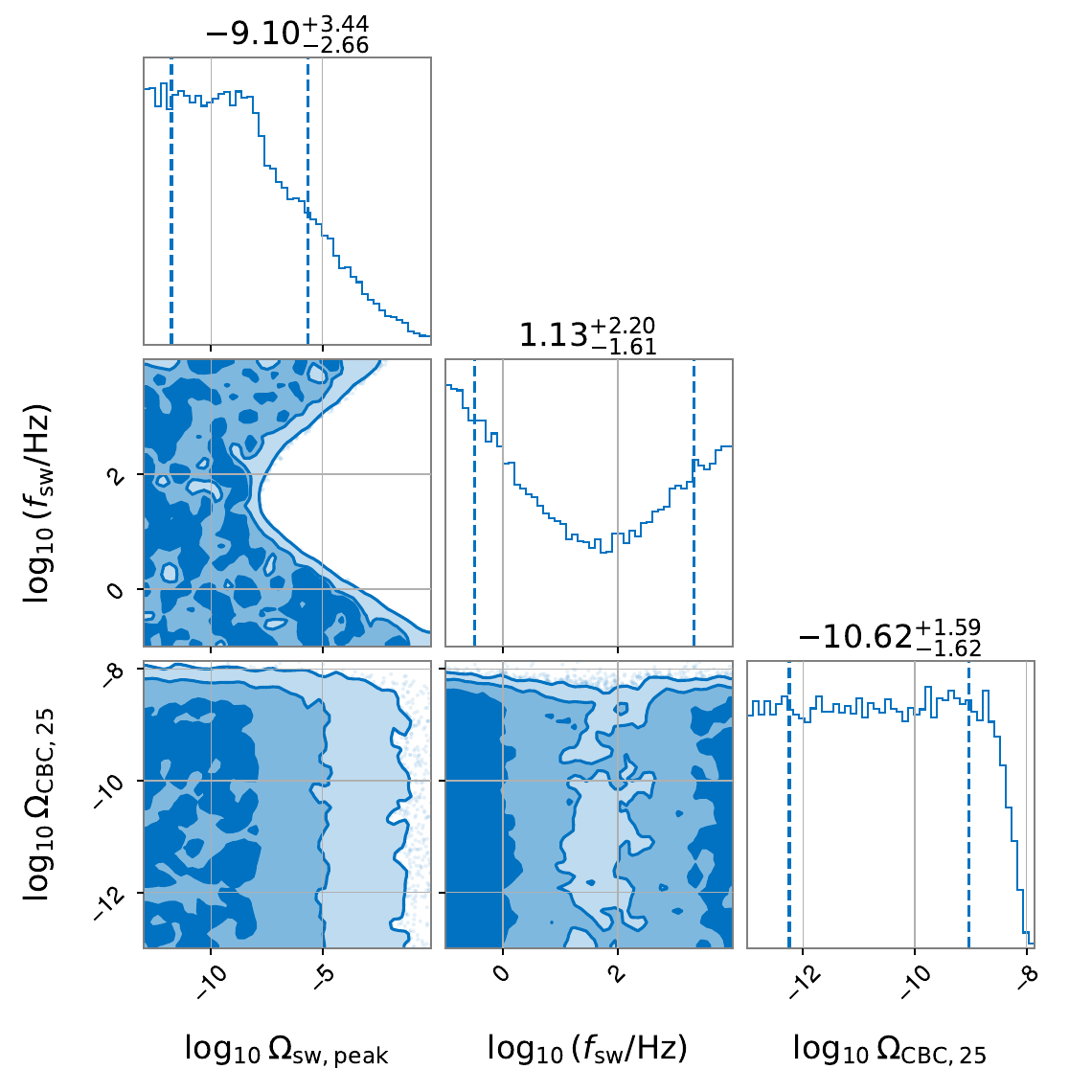}
    \caption{
    Posterior probability distribution for the joint GWB model consisting of the sound-wave component and an unresolved compact-binary-coalescences (CBCs) background inferred from the LVK O1-O4a data for parameters $\Omega_{\rm sw,peak},f_{\rm sw}$ and $\Omega_{\rm CBC,25}$. The one-dimensional marginalized posterior distributions are shown in the upper-left, central, and lower-right diagonal panels, respectively, while the off-diagonal panels show the two-dimensional marginalized posterior distributions. The blue dashed vertical lines represent the 16th and 84th percentiles, respectively. The values above the diagonal panels report the posterior median and the corresponding 16th--84th percentile interval. The dark- and light-blue contours represent the 68\% and 95\% credible regions, respectively. The logarithmic Bayes factor relative to the noise-only hypothesis is $\ln\mathcal{B}^{\rm SW+CBC}_{\rm noise} =-0.865 \pm 0.008$.}
    \label{fig:sw_cbc_joint_corner}
\end{figure}

In Fig.~\ref{fig:sw_cbc_joint_corner}, we present the posterior distributions for the joint GWB model consisting of the sound-wave component and an unresolved compact-binary-coalescences (CBCs) background defined by Eq.~\eqref{eq:combined_GWB_model}, inferred from the LVK O1-O4a data. The logarithmic Bayes factor with respect to the noise-only hypothesis is $\ln\mathcal{B}^{\rm CBC+SW}_{\rm noise} = -0.865 \pm 0.008$ for the joint GWB model. The logarithmic Bayes factor provides no evidence in favor of the joint GWB model over the noise-only hypothesis. We therefore use the posterior distribution to constrain the sound-wave contribution.
%Specifically, after marginalizing over $\Omega_{\rm CBC,25}$,
%we construct the 95\% credible region in the $\{\log_{10}\Omega_{\rm sw,peak},\log_{10}f_{\rm sw}\}$ parameter space.
After marginalizing over $\Omega_{\rm CBC,25}$,
we construct the highest posterior density (HPD) region containing $95\%$ of
the marginalized probability distribution in the $\{\log_{10}\Omega_{\rm sw,peak},\log_{10}f_{\rm sw}\}$ plane. Under the adopted priors, we then define the exclusion region at the $95\%$ credible level as the region outside the HPD region.

\begin{figure}[H]
    \centering
    \includegraphics[width=1\textwidth]
    {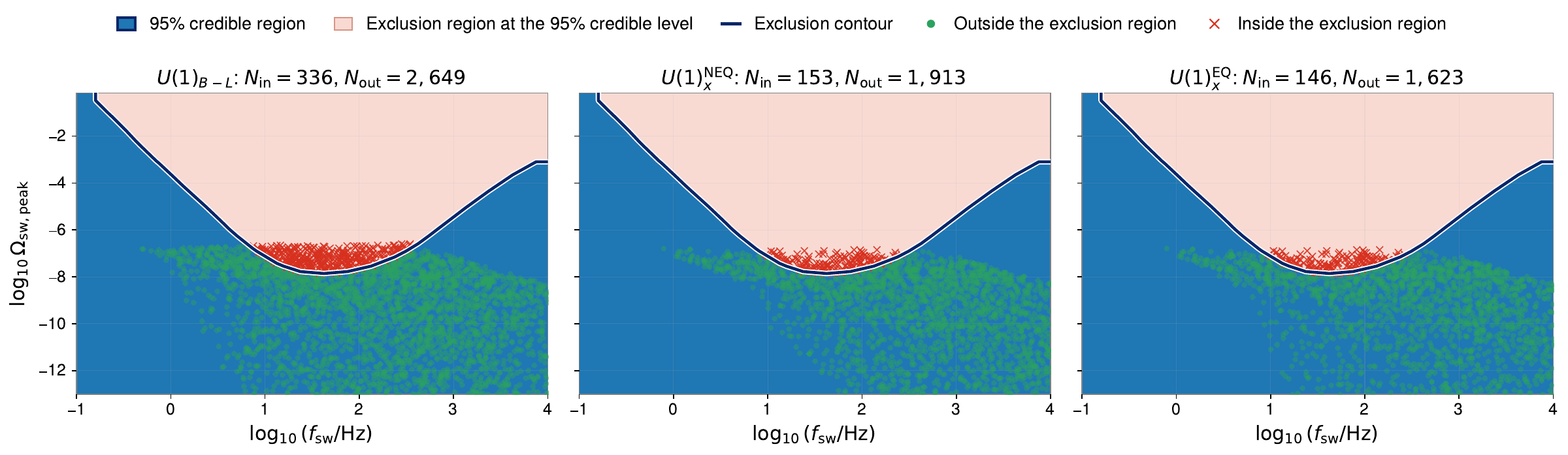}
    \caption{
    The blue area represents the 95\% credible region in the $\{\log_{10}\Omega_{\rm sw,peak},\log_{10}f_{\rm sw}\}$ parameter space, after marginalizing over $\Omega_{\rm CBC,25}$, while the light coral area represents the exclusion region at the $95\%$ credible level. The dark blue line represents the exclusion contour. Green circles represent benchmark points lying outside the exclusion region, while red crosses represent benchmark points inside it. $N_{\rm in}$ and $N_{\rm out}$ denote the numbers of benchmark points inside and outside the exclusion region, respectively.}
    \label{fig:joint_marginalized_posterior_model_classification_95}
\end{figure}

In Fig.~\ref{fig:joint_marginalized_posterior_model_classification_95}, we project the benchmark points
onto the $\{\log_{10}\Omega_{\rm sw,peak},\log_{10}f_{\rm sw}\}$ parameter space for
$U(1)_{B-L}$, $U(1)_x^{\rm NEQ}$, and $U(1)_x^{\rm EQ}$ benchmark models,
and compare them with the exclusion region at the $95\%$ credible level defined above.
We restrict this posterior-based classification to benchmark points whose predicted peak amplitudes
and frequencies lie within the adopted priors. Benchmark points outside the adopted prior ranges remain unclassified.
We use different colors to classify benchmark points lying inside and outside the exclusion region at the $95\%$ credible level.
Among the benchmark points within the adopted prior ranges,
\BLOutside{} of \BLInsidePrior{} \(U(1)_{B-L}\) benchmark points, \NEQOutside{} of \NEQInsidePrior{} \(U(1)_x^{\rm NEQ}\) benchmark points, and \EQOutside{} of \EQInsidePrior{} \(U(1)_x^{\rm EQ}\) benchmark points fall inside the exclusion region at the $95\%$ credible level and are therefore excluded under the LVK data constraints.

\begin{figure}[H]
    \centering
    \includegraphics[width=\textwidth]
    {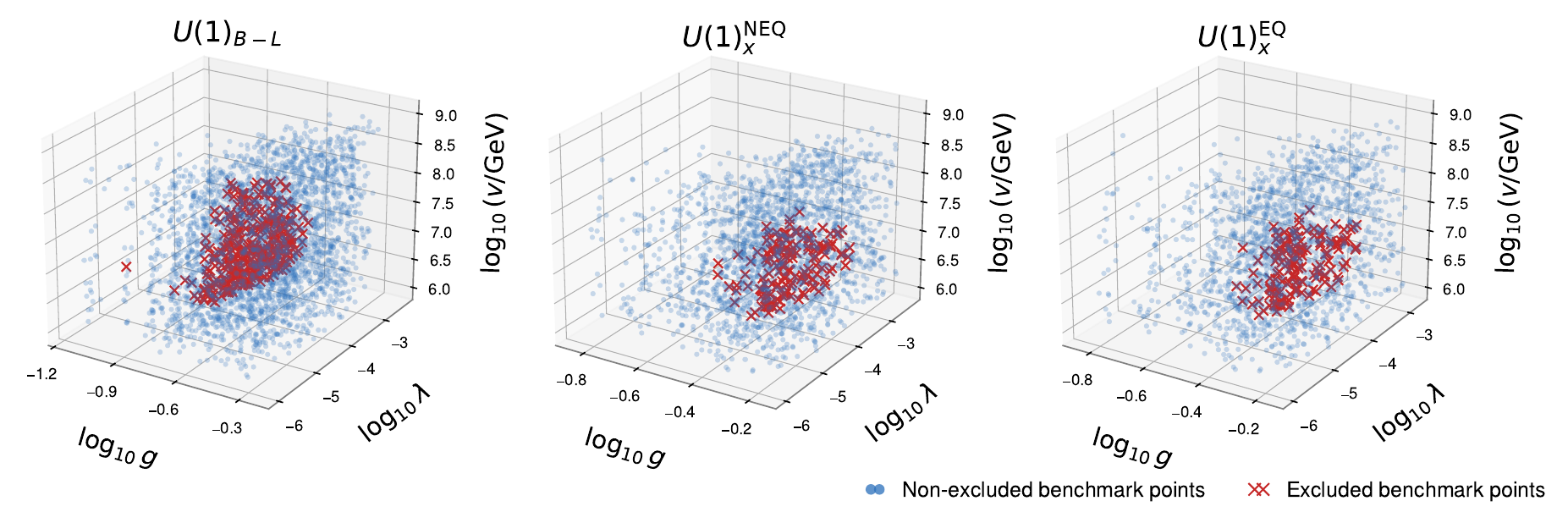}
    \caption{
    Distribution of the benchmark points within the adopted prior ranges in the $\{\log_{10}g,\log_{10}\lambda,\log_{10}(v/\mathrm{GeV})\}$ microscopic parameter space for the $U(1)_{B-L}$ (left), $U(1)_x^{\rm NEQ}$ (middle), and $U(1)_x^{\rm EQ}$ (right) benchmark models, retaining the classification determined in Fig.~\ref{fig:joint_marginalized_posterior_model_classification_95}. Blue circles represent non-excluded benchmark points whose corresponding coordinates $(\log_{10}\Omega_{\rm sw,peak},\log_{10}f_{\rm sw})$ lie outside the exclusion region at the $95\%$ credible level, while red crosses represent excluded benchmark points with corresponding coordinates lie inside it.}
    \label{fig:microscopic_parameter_classification_3d_95}
\end{figure}

In Fig.~\ref{fig:microscopic_parameter_classification_3d_95},
we project the benchmark points within the adopted prior ranges
onto the microscopic parameter space
$\{\log_{10}g,\log_{10}\lambda,\log_{10}(v/\mathrm{GeV})\}$.
Each benchmark point retains its classification according to whether
its predicted peak amplitude and frequency lie inside or
outside the exclusion region at the $95\%$ credible level shown in
Fig.~\ref{fig:joint_marginalized_posterior_model_classification_95}.

\section{Conclusion and outlook}\label{Sec:con}

In this work, we investigated gravitational waves from high-scale
first-order phase transitions in the $U(1)_x$ and $U(1)_{B-L}$ models
and confronted their predictions with LIGO--Virgo--KAGRA O1--O4a observations.
The analysis connects symmetry breaking at scales of order
$10^6$--$10^9~{\rm GeV}$ to stochastic backgrounds accessible to ground-based detectors.
The $U(1)_x$ model provides a simple setting for studying hidden sector dynamics,
while the $U(1)_{B-L}$ model offers a framework for exploring the origin of neutrino masses
and the possible role of $B-L$ breaking in generating the cosmic matter--antimatter asymmetry.
The two models share an Abelian Higgs sector, which allows us to treat their phase transitions
in a common framework while accounting for how their different matter
content affects the thermal evolution and the resulting gravitational wave spectra.
By focusing on these minimal $U(1)$ extensions, with no new fermions
beyond the three right-handed neutrinos required in the $U(1)_{B-L}$ model,
we can use the LVK O1--O4a data to identify the regions of each
model's parameter space excluded at the 95\% credible level under the adopted priors.

The theoretical framework of our calculation is the gauge-independent low-temperature
effective action formulation developed in~\cite{Feng:2025wvc,Feng:2026iqo}.
By organizing the potential and derivative terms consistently with
the Nielsen identities and coupling power counting, this formulation
retains approximate gauge independence of the tunneling action and
provides a systematic description of the supercooled transitions
studied here. We verified in both models that $S_3(T)/T\ll S_4(T)$
throughout the temperature range relevant for percolation, justifying
the use of the thermal tunneling exponent.
We also determined the characteristic bubble separation from the
full nucleation history and included reheating in the cosmological
redshift of the spectra. These ingredients are particularly relevant
for strongly supercooled transitions, for which the percolation and
reheating temperatures can differ substantially.
The resulting signals are generally dominated by sound waves in the plasma for the parameter points considered.
Our analysis thus provides gauge-independent predictions for gravitational waves from high-scale $U(1)$ symmetry breaking.

Our scans show that high-scale symmetry breaking transitions favor
lower percolation temperatures relative to the gauge boson mass
and smaller scalar quartic couplings.
The largest gravitational wave amplitudes remain approximately
constant across a broad range of symmetry breaking scales,
provided that the number of relativistic degrees of freedom varies little.
Increasing the symmetry breaking scale shifts these strong signals toward higher frequencies,
bringing them into the LVK band while preserving comparable amplitudes.
Our comparison of three representative benchmarks in the
$U(1)_x^{\rm NEQ}$, $U(1)_x^{\rm EQ}$, and $U(1)_{B-L}$ scenarios
further shows that conventional gauge-dependent calculations,
including those in the commonly used Landau gauge, can lead to
opposite conclusions regarding exclusion at the 95\% credible level
compared with the gauge-independent formulation.
These comparisons demonstrate the importance of using the
gauge-independent formulation to interpret gravitational wave
constraints on supercooled phase transitions and assess their prospects for detection in future searches.

Using the O1--O4a data, we performed a joint Bayesian analysis of
the sound wave signal and an unresolved compact-binary-coalescence
background. We find a logarithmic Bayes factor relative to the
noise-only hypothesis of
$\ln\mathcal{B}^{\rm SW+CBC}_{\rm noise}=-0.865 \pm 0.008$,
with no evidence favoring the joint background model.
After marginalizing over the compact-binary background amplitude,
we compared the benchmark model predictions with the exclusion region at the $95\%$ credible level
in the sound wave peak-amplitude--frequency plane.
Among the sampled points within the adopted prior ranges, \BLOutside{} of \BLInsidePrior{}  \(U(1)_{B-L}\) benchmarks, \NEQOutside{} of \NEQInsidePrior{} \(U(1)_x^{\rm NEQ}\) benchmarks, and \EQOutside{} of \EQInsidePrior{} \(U(1)_x^{\rm EQ}\) benchmarks lie inside this region.
Mapping this comparison to the microscopic parameters shows how
present observations already test the large gravitational wave
signals produced by strong supercooled transitions in the explored
parameter windows.

Gravitational wave searches thus provide observational access to
high-scale symmetry breaking through its early Universe dynamics.
This is especially valuable for hidden sectors whose microscopic
properties remain inaccessible to conventional particle searches.
Improved sensitivity in future observing runs, together with ET
and CE, will extend the reach of this program.
Using a gauge-independent formulation is essential for obtaining
model-intrinsic predictions and drawing reliable conclusions from these observations.
The low-temperature formulation and gravitational wave predictions
presented here provide a concrete basis for probing new gauge sectors
at energy scales far beyond the reach of laboratory experiments.
AI-assisted parameter exploration, such as the Proximal Policy
Optimization approach developed in a recent work~\cite{Feng:2026pso},
can further accelerate searches for models with potentially detectable gravitational wave signals.\\

\noindent\textbf{Acknowledgments:}

This material is based upon work supported by NSF's LIGO Laboratory
which is a major facility fully funded by the National Science Foundation.
We thank Zi-Hui Zhang for collaborating with us during the initial stage of this work.
WZF is supported in part by the National Natural Science Foundation of China under Grants
No. 12675139 and No. 11935009.
HKG is supported in part by the National Natural Science Foundation of China under Grants
No. 12547104 and No. 12475109.

%\newpage

\end{document}

%% file: macros.txt
\newcommand{\BLInsidePrior}{2985}
\newcommand{\BLOutside}{336}
\newcommand{\NEQInsidePrior}{2066}
\newcommand{\NEQOutside}{153}
\newcommand{\EQInsidePrior}{1769}
\newcommand{\EQOutside}{146}